\documentclass[a4,11pt]{article}
\usepackage{longtable}
\usepackage{xltabular}
\usepackage{array}
\usepackage{caption}
\usepackage{multirow}
\usepackage{amssymb}
\usepackage{amsmath}
\usepackage[pdftex]{graphicx}
\usepackage{cite}
\usepackage{slashed}
\usepackage{bm}
\usepackage[top=2.5cm, bottom=2.0cm, left=2.5cm, right=2cm]{geometry}

\begin{document}

\begin{center}
{\large {\bf The contribution of new physics on the $\mu^+\nu \bar{q}_i q_j$ final state at muon colliders in Randall-Sundrum model}}
\\

\vspace*{1cm}

{ Bui Thi Ha Giang$^{a, }$ \footnote{e-mail: giangbth@hnue.edu.vn}, Dang Van Soa$^{b }$}\\

\vspace*{0.5cm}
 $^a$ Hanoi National University of Education, 136 Xuan Thuy, Hanoi, Vietnam\\
$^b$ Faculty of Applied Sciences, University of Economics - Technology for Industries,\\
456 Minh Khai, Hai Ba Trung, Hanoi, Vietnam
\end{center}

\begin{abstract}
	
\hspace*{1cm}
We investigate the semileptonic production of W boson pairs at future high energy muon colliders through the process $ \mu^+\mu^-\to W^+W^-\to\mu^+\nu_\mu\,\bar q_i q_j,$ considering six exclusive final state channels. The effects of Randall–Sundrum (RS) Kaluza–Klein (KK) gravitons, radion–Higgs mixing, and anomalous $WW\gamma$ and WWZ couplings are examined at center-of-mass energies of $\sqrt{s}=$3, 10, and 14 TeV. For the RS contribution, we adopt a representative benchmark with $m_{G_1}=4.59~\mathrm{TeV}$, corresponding to the observed 95\% confidence level lower mass limit obtained from the dimuon channel at the LHC for $k/\overline{M}_{\mathrm{Pl}}=0.1$. We analyze the dependence of the cross-sections and forward–backward asymmetry on the collider energy, beam polarization, and model parameters. The results show that the Standard Model (SM) electroweak contribution dominates the total cross-section, while the KK graviton contribution exhibits a resonant enhancement when its mass approaches the center-of-mass energy. The radion–Higgs contribution is considerably suppressed in the considered parameter space. A characteristic sign change in the forward–backward asymmetry around the KK-graviton resonance is also observed, indicating the impact of the interference between the new physics (NP) and SM amplitudes. Finally, we estimate the sensitivities to the anomalous triple gauge couplings using a $\chi^2$ analysis. The resulting constraints demonstrate the importance of beam polarization and integrated luminosity, while also showing that systematic uncertainties can substantially weaken the attainable sensitivities. These findings illustrate the potential of future multi-TeV muon colliders to probe NP in semileptonic W-pair production.
\end{abstract}


\section{Introduction}
\hspace*{1cm} The production of W boson pairs provides a sensitive probe of the electroweak gauge structure of the SM, particularly of its non Abelian nature. The process is especially interesting because its amplitudes involve both the interactions of gauge bosons
with fermions and the triple gauge boson vertices $WW\gamma$ and $WWZ$. At high energies, the interplay between the $s$-channel $\gamma/Z$ exchange and the $t$-channel neutrino exchange is essential for maintaining the proper high energy behavior of the scattering
amplitude. Any modification of the triple gauge boson interactions can therefore affect the production rates as well as the angular distributions of the final state W bosons and their decay products. This makes $W^+W^-$ production an important channel for testing the
electroweak sector and searching for indirect effects of physics beyond the SM (BSM) \cite{Hagiwara1987, Hagiwara1993,Degrande2013,LEPReview2013}.\\
\hspace*{1cm}The properties of $W$-pair production have been studied extensively at both electron-positron and hadron colliders. At LEP, measurements by the ALEPH, DELPHI, L3, and OPAL Collaborations provided stringent tests of the SM predictions for the total and differential $W^+W^-$ production cross-sections and the properties of the W boson\cite{LEPReview2013,ALEPH1999,L3WW2004,L3TGC2004}. In particular, using a data sample of $629.4~\mathrm{pb}^{-1}$ collected at center-of-mass energies between 189 and 209 GeV, the L3 Collaboration measured the hadronic branching fraction to be $\mathrm{Br}(W\to\mathrm{hadrons})= 67.50\pm0.42\,(\mathrm{stat.})\pm0.30\,(\mathrm{syst.})\%$. The same data set was also used to study the differential distributions in the semileptonic $qqe\nu$ and $qq\mu\nu$ channels \cite{L3WW2004}. Measurements of the CP conserving triple gauge boson couplings were also performed using hadronic and semileptonic W-pair events at LEP \cite{L3TGC2004}. At the Tevatron, the D0 Collaboration reported the first evidence for $WW+WZ$ production in the lepton plus jets final state, with a significance of $4.4\sigma$, while the CDF Collaboration subsequently reported its observation in the same final state topology \cite{D0WW2009,CDFWW2010}. At the LHC, the ATLAS and CMS Collaborations have measured semileptonic diboson production and searched for anomalous gauge interactions in
$WW/WZ$ events \cite{ATLASSemileptonic2017,CMSSemileptonic2017,CMSaTGC2019}.
Searches for heavy resonances in semileptonic diboson final states have also been carried out at 13 TeV, extending the experimental tests to the high mass regime
\cite{ATLASWWRes2018,ATLASDiboson2020}. Taken together, these measurements establish semileptonic diboson production as a useful channel for studying both the electroweak gauge interactions and possible new resonant contributions.\\
\hspace*{1cm}Among the different W pair decay modes, the semileptonic channel $W^+W^-\to\ell\nu q_i\bar q_j$ offers a favorable balance between signal yield and event reconstruction. The hadronic decay of one W boson has a relatively large branching fraction, while the
charged lepton and missing transverse momentum from the other W decay provide an identifiable event signature. In addition, the presence of only one neutrino makes the reconstruction of the diboson system less ambiguous than in the fully leptonic channel. The semileptonic topology is not free from experimental backgrounds, however, processes such as $W+$jets and top quark production must be controlled in realistic measurements \cite{ATLASSemileptonic2017,CMSSemileptonic2017,ATLASDiboson2020}. An important feature of $W^+W^-$ production is its sensitivity to the triple gauge boson vertices $WW\gamma$ and $WWZ$. In the commonly used CP conserving phenomenological parametrization, possible deviations from the SM are described by the parameters $\Delta\kappa_\gamma$, $\lambda_\gamma$,
$\Delta\kappa_Z$, and $\lambda_Z$. These parameters modify the magnitude and kinematic dependence of the $WWV$ interaction ($V=\gamma,Z$), and can consequently be constrained through cross-section measurements and angular observables
\cite{Hagiwara1987,Hagiwara1993,Degrande2013}. Experimental searches at the LHC have investigated anomalous $WW\gamma$ and $WWZ$ interactions in semileptonic diboson events,
while more recent measurements have further constrained triple gauge interactions in other diboson channels \cite{CMSSemileptonic2017,CMSaTGC2019,CMSWZaTGC2022}. The sensitivity of these interactions to beam polarization and W boson polarization observables has also been studied in future lepton collider scenarios \cite{Rahaman2020,Subba2023}. Related analyses have considered anomalous gauge interactions at the LHeC and in photon induced collisions at future muon colliders \cite{Cakir2014,SporKoksal2022}. These studies motivate
complementary investigations of the same gauge structures in high energy muon antimuon annihilation.\\
\hspace*{1cm}In addition to anomalous gauge interactions, the production of W boson pairs may receive contributions from new particles predicted in extensions of the SM. The RS
model provides an attractive framework in which the hierarchy between the electroweak and Planck scales is generated by the exponential warp factor of a five-dimensional spacetime
\cite{RandallSundrum1999,RandallSundrumAlternative1999}. In the RS1 realization, the graviton propagates in the five-dimensional bulk and appears in the four-dimensional
effective theory as a tower of massive spin-2 KK excitations. These states couple to the SM energy momentum tensor with a strength set by the warped scale, and can therefore
contribute appreciably to high energy scattering processes \cite{Davoudiasl2000,Davoudiasl2001}. Depending on the model parameters, the lightest KK-graviton mode $G_1$ can produce a resonant enhancement when its mass approaches the available
center-of-mass energy. Its effects on diboson production have been investigated in several collider settings, including $W^+W^-\gamma$ and $W^+W^-Z$ production at the LHC and CLIC
\cite{LiMaZhang2013}.\\
\hspace*{1cm}The scalar sector of the RS framework also contains the radion, which is associated with fluctuations in the separation between the two branes. The size of the extra dimension can be stabilized through the mechanism proposed by Goldberger and Wise, in which
a bulk scalar field generates a potential for the modulus \cite{GoldbergerWise1999,GoldbergerWiseBulk1999, GoldbergerWiseModulus2000}. The radion couples to the trace of the SM energy momentum tensor and can therefore contribute to
processes involving massive gauge bosons \cite{Csaki2001,Giudice2001}. Furthermore, a non-minimal curvature Higgs interaction of the form $\xi R H^\dagger H$ induces mixing between the radion and the Higgs boson. Consequently, the physical scalar states are mixtures of the original Higgs and radion fields, with modified couplings to SM particles \cite{Dominici2003,HewettRizzo2003}. The phenomenological consequences of this mixing have been investigated in hadronic, electron-positron, and photon collider processes \cite{Cheung2003,Cheung2004,Cheung2005}. More recent studies have also examined the constraints on the mixed Higgs-radion sector arising from the absence of high mass
signals at the LHC \cite{Ahmed2017}. In the present work, we consider both the lightest KK-graviton excitation and the radion-Higgs mixed scalar sector, allowing their contributions
to be examined together with those from anomalous triple gauge-boson interactions.\\
\hspace*{1cm}The parameter space of RS models has been constrained by searches for high mass resonances at the LHC. Searches in semileptonic diboson final states have tested heavy scalar, vector, and tensor resonances, including interpretations
based on warped extra dimensions \cite{ATLASWWRes2018,ATLASDiboson2020}. Complementary
constraints have been obtained from high mass dilepton searches by the ATLAS and CMS Collaborations \cite{ATLASHighMassDilepton2017,CMSHighMassDilepton2018}.
In particular, the CMS Collaboration searched for resonant and non-resonant phenomena in dielectron and dimuon final states using proton-proton collision data at $\sqrt{s}=13~\mathrm{TeV}$, corresponding to an integrated luminosity of up to $140~\mathrm{fb}^{-1}$ 
\cite{CMSHighMassDilepton2021}. For the KK-graviton interpretation with $k/\overline{M}_{\mathrm{Pl}}=0.1$, the observed 95\% CL lower mass limit from the dimuon channel is $4.59~\mathrm{TeV}$. The corresponding limit obtained by combining the
dielectron and dimuon channels is stronger. We therefore adopt $m_{G_1}=4.59~\mathrm{TeV}$ as a reference value corresponding to the observed lower limit from the dimuon
channel, without interpreting it as a benchmark lying above the combined dilepton exclusion bound.\\
\hspace*{1cm}Future multi-TeV muon colliders offer an interesting
environment for studying electroweak interactions and searching for new particles. Because the initial state particles are elementary leptons, muon colliders avoid the parton distribution function convolution inherent to proton collisions, providing a well-defined nominal lepton antilepton center-of-mass energy for the hard
process. Moreover, the muon mass is approximately 207 times larger than the electron mass, which greatly suppresses synchrotron radiation losses and makes multi-TeV circular acceleration conceivable \cite{Ankenbrandt1999,Delahaye2019,Long2021}.
The proposed muon collider programme includes a 3 TeV stage as a possible step toward a machine operating at 10 TeV or beyond \cite{DeBlas2022,AlAli2022,Accettura2023}.
At the same time, the short muon lifetime and the backgrounds generated by muon decays pose substantial challenges for accelerator operation and detector
performance, motivating dedicated studies of detector technologies and beam-induced backgrounds \cite{Jindariani2022,Black2024,ForslundMeade2022}.
The growing importance of electroweak vector boson fusion at multi-TeV energies is another characteristic feature of this collider environment
\cite{Costantini2020}. Precision predictions for multi-boson production at 3, 10, and 14 TeV have also been developed, highlighting the need to account for
electroweak radiative effects at high energies \cite{Bredt2022}. The annihilation process
$\mu^+\mu^-\to W^+W^-$ considered here is therefore a well defined and complementary channel within the broader electroweak physics programme of a muon collider. We take $\sqrt{s}=3$, $10$, and $14~\mathrm{TeV}$ as representative energy benchmarks for the present phenomenological study. The longitudinal beam polarizations, $P_{\mu^-}$ and $P_{\mu^+}$, are treated as parameters, allowing us to examine how different polarization configurations affect the relative contributions of the SM and NP amplitudes.\\
\hspace*{1cm}In this work, we investigate the semileptonic processes $\mu^+\mu^-\to W^+W^-\to \mu^+\nu_\mu\,\bar q_i q_j,$considering six exclusive partonic channels, $\bar u d, \bar c s, \bar u s, \bar c d, \bar c b, \bar u b.$ The analysis incorporates the SM electroweak contributions, the exchange of the first KK-graviton excitation, the radion-Higgs mixed scalar sector, and CP-conserving anomalous $WW\gamma$ and $WWZ$ couplings. By treating the six quark-flavor channels separately, we examine the impact of the corresponding CKM matrix elements on the cross-sections and projected sensitivities. The study includes the dependence of the cross-sections and expected event yields on the collider energy and longitudinal beam polarization. The forward-backward asymmetry $A_{\mathrm{FB}}$ is also analyzed, with particular attention to the interference effects associated with the KK-graviton resonance. Finally, a $\chi^2$ analysis is performed to estimate the sensitivity to $\Delta\kappa_\gamma$, $\lambda_\gamma$,
$\Delta\kappa_Z$, and $\lambda_Z$ under different assumptions about systematic uncertainties.
The flavor separated final states are treated at the parton level; detector acceptance, jet reconstruction, flavor-tagging efficiencies, and realistic event backgrounds are not included in the present analysis. The results are intended to provide a systematic
phenomenological assessment of semileptonic $W$-pair production as a probe of new physics at
future multi-TeV muon colliders.\\
\hspace*{1cm} This paper is arranged as follows. The theoretical framework is introduced in Section II. The contribution of new physics in the final state $\mu^{+}\nu\overline{q}_{i}q_{j}$ at muon colliders are calculated in detail in Section III. Finally, we summarize our results and make conclusions in Section IV.

  \section{Theoretical framework}
\hspace*{1cm}The RS model (specifically the RS1 scenario) provides a framework for resolving the electroweak gauge hierarchy problem via a warped five-dimensional (5D) spacetime geometry bounded by two 3-branes under an $S^1/\mathbb{Z}_2$ orbifold symmetry \cite{RandallSundrum1999}. The 5D non-factorizable metric is parameterized as \cite{Davoudiasl2001}
\begin{equation}
ds^2 = e^{-2k r_c |y|} \eta_{\mu\nu} dx^\mu dx^\nu - r_c^2 dy^2,
\end{equation}
where $k$ represents the 5D curvature scale of the order of the Planck mass $M_{\text{Pl}}$, $r_c$ denotes the compactification radius of the extra dimension, and $y \in [0, \pi]$ is the compactification coordinate. The ultraviolet (UV) brane is positioned at $y=0$, whereas the infrared (IR) or visible brane is located at $y=\pi$. The exponential warp factor $e^{-k r_c \pi}$ dynamically suppresses energy scales on the IR brane, naturally generating the TeV electroweak scale from the fundamental Planck scale when $k r_c \sim 10$, therefore the hierarchy problem has been addressed.\\
\hspace*{1cm}After the compact extra dimension is taken into account, the four dimensional gravitational field contains the ordinary massless graviton together with a tower of massive spin-2 KK modes. For the fields localized on the IR brane, the interaction of the KK-gravitons $G^{n}_{\mu\nu}(x)$ with the SM energy-momentum tensor $T^{\mu\nu}_{SM}$ is described by \cite{folga}
\begin{equation}\label{LKK}
\mathcal{L}_{\text{KK}} = -\frac{1}{M_{\text{Pl}}} T^{\mu\nu}_{SM}(x) G^{0}_{\mu\nu}(x) - \frac{1}{\Lambda} T^{\mu\nu}_{SM}(x) \sum_{n=1}^\infty G^{n}_{\mu\nu}(x),
\end{equation}
where $\Lambda = M_{\text{Pl}} e^{-k \pi r_c}$ represents the effective scale. The vacuum expectation value (VEV) of the radion field $\Lambda_{\phi}$ is related to the effective scale $\Lambda$ such that $\Lambda_{\phi} = \sqrt{6}\Lambda$ \cite{park}. Since the massless zero mode \(G^0_{\mu\nu}\) corresponds to the ordinary four dimensional graviton and its coupling is suppressed by the Planck scale, its contribution to the high energy processes considered here is negligible. We therefore focus on the massive KK sector and retain only the lightest mode \(G^1_{\mu\nu}\) (signed $G_{1}$). The tree level energy-momentum tensor and its trace are explicitly given by
\begin{equation}
\begin{aligned}
T^{\mu\nu}_{\text{SM}} = {} & \frac{i}{4} \bar{\psi} \left( \gamma^\mu D^\nu + \gamma^\nu D^\mu \right) \psi - \frac{i}{4} \left( D^\nu \bar{\psi} \gamma^\mu + D^\mu \bar{\psi} \gamma^\nu \right) \psi \\
& - \eta^{\mu\nu} \left( \bar{\psi} \gamma^\rho D_\rho \psi - m_\psi \bar{\psi}\psi \right) + \frac{1}{4} \eta^{\mu\nu} F_{\lambda\rho}F^{\lambda\rho} - F^{\mu\lambda}F_\lambda{}^\nu + \dots ,
\end{aligned}
\end{equation}
and
\begin{equation}
T^\mu_\mu = \sum_f m_f \bar{f}f - 2 m_W^2 W_\mu^+ W^{-\mu} - m_Z^2 Z_\mu Z^\mu + \dots
\end{equation}
The physical masses of the KK-graviton modes are given by
\begin{equation} \label{mGn}
m_{G_{n}} = k x_n e^{-k\pi r_{c}}, 
\end{equation}
where $x_n$ are the zeroes of the Bessel function $J_1$. \\
\hspace*{1cm} The radion, as for the KK-graviton case, also couples with SM particles through the trace of the energy-momentum tensor $T^{\mu}_{\mu}$ \cite{berna}. The radion Lagragian is given by the following form \cite{GoldbergerWiseModulus2000, csaki}:
\begin{equation}
\mathcal{L}_{\phi} = \frac{1}{2} (\partial_{\mu}\phi)(\partial^{\mu}\phi) - \frac{1}{2}m_{\phi}^{2}\phi^{2}+\frac{1}{\sqrt{6}\Lambda}\phi T^{\mu}_{\mu} + \frac{\alpha_{EM}C_{EM}}{8\pi\sqrt{6}\Lambda}\phi F_{\mu\nu}F^{\mu\nu} + \frac{\alpha_{S}C_{3}}{8\pi\sqrt{6}\Lambda}\phi\sum_{a}F^{a}_{\mu\nu}F^{a\mu\nu}.
\end{equation} 
where $F_{\mu\nu}$, $F^{a}_{\mu\nu}$ are the Maxwell and $SU_{c}(3)$ Yang-Mills tensors, respectively.  The $C_{3}$ and $C_{EM}$ are given by in Ref.\cite{folga}.\\
\hspace*{1cm}Gauge invariant mixing between the gravity sector and the scalar sector on the visible brane is mediated by a non-minimal curvature scalar coupling action \cite{Dominici2003}
\begin{equation}
S_\xi = \xi \int d^4x \sqrt{g_{\text{vis}}} R(g_{\text{vis}}) \hat{H}^\dagger \hat{H},
\end{equation}
where $\xi$ is the dimensionless Higgs-radion mixing parameter, $R(g_{\text{vis}})$ is the 4D Ricci scalar, and $\hat{H}$ is the unscaled Higgs doublet on the IR brane. When $\xi \neq 0$, the gauge kinetic terms are cross-coupled, requiring a conformal transformation and a bi-orthogonal matrix transformation to diagonalize the kinetic and mass terms into the physical mass eigenstates: the Higgs dominated state ($h$) and the radion dominated state ($\phi$)
\begin{equation}
\begin{pmatrix} h_0 \\ \phi_0 \end{pmatrix} = \begin{pmatrix} 1 & 6\xi\gamma/Z \\ 0 & -1/Z \end{pmatrix} \begin{pmatrix} \cos\theta & \sin\theta \\ -\sin\theta & \cos\theta \end{pmatrix} \begin{pmatrix} h \\ \phi \end{pmatrix} \equiv \begin{pmatrix} d & c \\ b & a \end{pmatrix} \begin{pmatrix} h \\ \phi \end{pmatrix},
\end{equation}
where $\gamma = v/\Lambda_\phi$ (with $v = 246\text{ GeV}$), $Z^2 = 1 + 6\gamma^2\xi(1-6\xi)$, and the mixing angle $\theta$ satisfies
\begin{equation}
\tan(2\theta) = \frac{12 \gamma \xi Z m_{h_0}^2}{m_{\phi_0}^2 - m_{h_0}^2 \left( Z^2 - 36 \xi^2 \gamma^2 \right)}.
\end{equation}
The physical masses of the mass-squared eigenvalues are explicitly obtained as
\begin{equation}\label{mhphi}
m_{\pm}^2 = \frac{1}{2 Z^2} \left[ m_{\phi_0}^2 + \beta m_{h_0}^2 \pm \sqrt{\left( m_{\phi_0}^2 + \beta m_{h_0}^2 \right)^2 - 4 Z^2 m_{\phi_0}^2 m_{h_0}^2} \right],
\end{equation}
with $\beta \equiv 1 + 6\xi^2\gamma^2$.
 The entire scalar sector is thus fully parameterized by five independent parameters: the radion mass $m_\phi$, the Higgs mass $m_h$, the VEV of radion field $\Lambda_\phi$, and the mixing parameter $\xi$, and the coupling parameter $\dfrac{k}{M_{Pl}}$. To have $Z^2 > 0$, $\xi$ must lie in the region\\
 \begin{equation}
 \frac{1}{12}\left(1 - \sqrt{1 + \frac{4}{\gamma^2}} \right) < \xi < \frac{1}{12}\left(1 + \sqrt{1 + \frac{4}{\gamma^2}} \right)
 \end{equation}
For the reliability of the RS solution and avoid too large bulk curvature, the ratio $\dfrac{k}{M_{Pl}}$ is usually taken around $0.01 \leq \dfrac{k}{M_{Pl}} \leq 0.1$ \cite{Cheung2004}.\\
\hspace*{1cm}Inverting Eq.\ref{mhphi} to express the unmixed mass parameters $(\beta m_{h_0}^2, m_{\phi_0}^2)$ in terms of the physical masses $m_+ = \max(m_h, m_\phi)$ and $m_- = \min(m_h, m_\phi)$ yields
    \begin{equation}
        \left[\beta m_{h_0}^2, m_{\phi_0}^2\right] = \frac{Z^2}{2} \left[ m_+^2 + m_-^2 \pm \sqrt{(m_+^2 + m_-^2)^2 - \frac{4\beta m_+^2 m_-^2}{Z^2}} \right].
        \label{minversion}
    \end{equation}
    To guarantee that the term under the square root in Eq.\ref{minversion} remains positive, the ratio of the physical masses must satisfy
    \begin{equation}
        \frac{m_+^2}{m_-^2} > 1 + \frac{2\beta}{Z^2}\left(1 - \frac{Z^2}{\beta}\right) + \frac{2\beta}{Z^2}\sqrt{1 - \frac{Z^2}{\beta}},
        \label{mbounds}
    \end{equation}
    where $1 - Z^2/\beta = 36\xi^2\gamma^2/\beta > 0$. Physically, Eq.\ref{minversion} dictates that the physical states $h$ and $\phi$ cannot be arbitrarily degenerate in mass, establishing a forbidden mass gap unless the mixing strength is negligible ($\xi \to 0$ or $\gamma \to 0$). The two-fold ambiguity in assigning the root branches in Eq.\ref{mbounds} is uniquely resolved by requiring $m_{h_0}^2 \to m_h^2$ in the decoupling limit $\xi \to 0$. \\
\hspace*{1cm} From Eq.\ref{mGn} and $\Lambda = M_{\text{Pl}} e^{-k \pi r_c}$, the relation between KK-graviton modes and the mixing parameters is shown as follows \cite{Dominici2003, rue}
 \begin{equation}
m_{G_{n}} = x_{n} \dfrac{k}{M_{Pl}} \Lambda.
\end{equation}
Therefore, a useful relation is noted that\\
\begin{equation} \label{relation}
m_{G_{1}} = x_{1} \dfrac{k}{M_{Pl}} \Lambda,
\end{equation}
where $m_{G_{1}}$ is the mass of first KK-graviton excitation, $x_{1} = 3.8$ is one of the zeroes of Bessel function $J_{1}$. With $k/M_{Pl} \leq 0.1$, the first KK-graviton excitation becomes the primary observable signature to elucidate the fundamental parameters of RS \cite{davo}. The lightest KK-graviton $G_{1}$ arising in the RS model of extra dimensions, with coupling parameters $k/M_{Pl}$ of 0.01, 0.05, and 0.1 \cite{CMSHighMassDilepton2018}, is excluded at 95$\%$ confidence level (CL) below 2.34, 3.96, and 4.59 TeV, respectively \cite{CMSHighMassDilepton2021}. Therefore, by using Eq.\ref{relation}, we evaluate the lower constraint of the scale $\Lambda = \dfrac{m_{G_{1}}}{x_{1}k/M_{Pl}} $ with 61.5789, 20.8421, and 12.0789 TeV for couplings $k/M_{Pl}$ of 0.01, 0.05, and 0.1, respectively. 
\section{Evaluation and results}
\hspace*{1cm} In this section, by using the decay channel of $W^{+}W^{-} \rightarrow \mu^{+}\nu\overline{q}_{i}q_{j}$, we investigate the influence of new physics on the semileptonic production at muon colliders in the RS model.\\	

\begin{figure}[!htb] 
\begin{center}
        \includegraphics[width=7.5cm, height= 4.5cm]{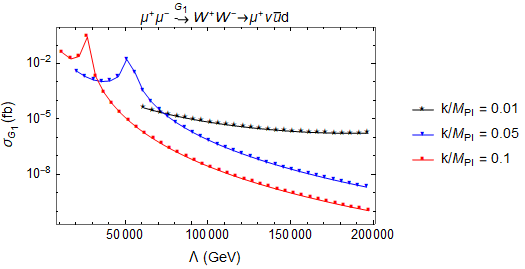} 
    \caption{\label{Fig.2} The cross-sections in case of KK-graviton propagator depend on the scale $\Lambda$ with coupling parameters $k/M_{Pl}$ of 0.01, 0.05, and 0.1, respectively. The parameters are chosen as $\sqrt{s} = 10$ TeV,  $(P_{\mu^{-}}, P_{\mu^{+}} )= (0.8,-0.8)$.} 
    \end{center}
\end{figure}

\hspace*{1cm}Now we consider the collision process $\mu^{+}\mu^{-} \rightarrow W^{+}W^{-}$,  
\begin{equation} \label{pt4}
\mu^{-}(p_{1}) + \mu^{+}(p_{2}) \    \rightarrow         W^{-} (k_{1}) + W^{+} (k_{2}).
\end{equation}
\hspace*{1cm}The transition amplitude representing s-channel is given by
\begin{equation}
M_{s} = M_{\gamma} + M_{Z} + M_{\phi} + M_{h} + M_{G_{1}},
\end{equation}
where
\begin{equation}
M_{\gamma} =  i \dfrac{e}{q^{2}_{s}}\overline{v}(p_{2})\gamma^{\sigma} u(p_{1}) \eta_{\sigma \beta} \varepsilon^{*}_{\mu} (k_{1}) \Gamma_{WW\gamma}^{\beta\mu\nu} \varepsilon^{*}_{\nu} (k_{2}),
\end{equation}
\begin{equation}
M_{Z} = -i \dfrac{g}{2 \cos \theta_{W} (q^{2}_{s} - m^{2}_{Z})}\overline{v}(p_{2}) \gamma^{\sigma} \left(-\frac{1}{2} + 2 \sin^{2}\theta_{W} - \frac{1}{2} \gamma_{5}\right) u(p_{1}) \left(\eta_{\sigma\beta} - \dfrac{q_{s\sigma}q_{s\beta}}{m^{2}_{Z}} \right) \varepsilon^{*}_{\mu} (k_{1})\Gamma_{WWZ}^{\beta\mu\nu} \varepsilon^{*}_{\nu} (k_{2})
\end{equation}
\begin{equation}
M_{\phi} = -i \dfrac{\overline{g}_{\mu\mu\phi}\overline{g}_{W\phi}}{q^{2}_{s} - m^{2}_{\phi}}\overline{v}(p_{2})u(p_{1}) \varepsilon^{*}_{\mu} (k_{1}) \left[\eta^{\mu\nu} - 2g^{W}_{\phi}\left(\left(k_{1}k_{2}\right)\eta^{\mu\nu} - k_{1}^{\nu}k_{2}^{\mu}\right)\right]\varepsilon^{*}_{\nu} (k_{2}),
\end{equation}
\begin{equation}
M_{h} = - i\dfrac{\overline{g}_{\mu\mu h}\overline{g}_{Wh}}{q^{2}_{s} - m^{2}_{h}}\overline{v}(p_{2})u(p_{1}) \varepsilon^{*}_{\mu} (k_{1}) \left[\eta^{\mu\nu} - 2g^{W}_{h}\left(\left(k_{1}k_{2}\right)\eta^{\mu\nu} - k_{1}^{\nu}k_{2}^{\mu}\right)\right]\varepsilon^{*}_{\nu} (k_{2}),
\end{equation}
\begin{equation}
\begin{aligned}
M_{G_{n}} = - & \dfrac{i}{4\Lambda^{2}}\varepsilon^{*}_{\mu} (k_{1}) (m^{2}_{W} C^{\mu\nu\alpha\beta} + W^{\mu\nu\alpha\beta})\varepsilon^{*}_{\nu} (k_{2})\dfrac{P_{\sigma\rho\alpha\beta}}{q_{s}^{2}-m^{2}_{G_{n}} + i m_{G_{n}} \Gamma_{n}} \times\\
&  \overline{v}(p_{2}) \left[\gamma^{\sigma}(p_{1}^{\rho} - p_{2}^{\rho}) + \gamma^{\rho}(p_{1}^{\sigma} - p_{2}^{\sigma}) - 2 \eta^{\sigma\rho} (\widehat{p_{1}} - \widehat{p_{2}} - 2m_{\mu}) \right].
\end{aligned}
\end{equation}
Here, $q_{s} = p_{1} + p_{2} = k_{1} + k_{2}$, $s = (p_{1} + p_{2})^{2}$ is the square of the collision energy. $\overline{g}_{\mu\mu\phi}, \overline{g}_{\mu\mu h}, \overline{g}_{W\phi}, \overline{g}_{Wh}$ are the couplings of Higgs/radion shown in Ref.\cite{Ahmed2017}. Anomalous couplings are shown in Ref.\cite{bhatia} as follows\\
\begin{equation}
i\Gamma^{WW\gamma}_{\mu\nu\lambda}(p_{1},p_{2},p_{3}) = ie\left[T_{\mu\nu\lambda}^{(0)}(p_{1},p_{2},p_{3}) + \Delta k_{\gamma}T_{\mu\nu\lambda}^{(1)}(p_{1},p_{2},p_{3}) + \dfrac{\lambda_{\gamma}}{M_{W}^{2}}T_{\mu\nu\lambda}^{(2)}(p_{1},p_{2},p_{3})\right],
\end{equation}
\begin{equation}
i\Gamma^{WWZ}_{\mu\nu\lambda}(p_{1},p_{2},p_{3}) = ie\left[T_{\mu\nu\lambda}^{(0)}(p_{1},p_{2},p_{3}) + \Delta k_{Z}T_{\mu\nu\lambda}^{(1)}(p_{1},p_{2},p_{3}) + \dfrac{\lambda_{Z}}{M_{W}^{2}}T_{\mu\nu\lambda}^{(2)}(p_{1},p_{2},p_{3})\right],
\end{equation}
where the $T_{\mu\nu\lambda}$ tensors are, respectively,
\begin{subequations}
\begin{align}
&T_{\mu\nu\lambda}^{(0)} = \eta_{\mu\nu}(p_{1}-p_{2})_{\lambda} + \eta_{\nu\lambda}(p_{2}-p_{3})_{\mu} + \eta_{\lambda\mu}(p_{3}-p_{1})_{\nu},\\
&T_{\mu\nu\lambda}^{(1)} = \eta_{\lambda\mu}p_{3\nu} - \eta_{\nu\lambda}p_{3\mu},\\
&T_{\mu\nu\lambda}^{(2)} = p_{1\lambda}p_{2\mu}p_{3\nu} - p_{1\nu}p_{2\lambda}p_{3\mu} - \eta_{\mu\nu}(p_{2}p_{3} p_{1\lambda} - p_{3}p_{1}p_{2\lambda}) - \eta_{\nu\lambda}(p_{3}p_{1} p_{2\mu} - p_{1}p_{2}p_{3\mu}) \eta_{\mu\lambda}(p_{1}p_{2} p_{3\nu} - p_{2}p_{3}p_{1\nu}).  
\end{align}
\end{subequations}
The parameters $\Delta \kappa_{V}$ and $\lambda_{V} (V = \gamma, Z)$ serve to quantify the strength of the beyond SM physics. Experiment results from W boson characterization constrain $\Delta \kappa_{V} = \kappa_{V} - 1$, indicating that these corrections cannot exceed a few percent.  The parameter $\lambda_{V}$ can be identified as follows: $\lambda_{V} \rightarrow \lambda_{V}/(1 + s/\Lambda^{2})^{2}$ \cite{navas}.\\
\hspace*{1cm} The transition amplitude representing t-channel can be written as
\begin{equation}
M_{t} = -\frac{g^{2}}{2} \varepsilon^{*}_{\nu} (k_{2}) \overline{v}(p_{2}) \gamma^{\mu} P_{L} \frac{\widehat{q}_{t}}{q^{2}_{t} - m^{2}_{\nu}} \varepsilon^{*}_{\mu} (k_{1}) \gamma^{\nu} P_{L} u(p_{1}).
\end{equation}
\hspace*{1cm}
 The total cross-section for the whole process can be calculated as follows
\begin{equation}
\sigma_{\mu^{+}\nu q_{i}q_{j}} = \sigma (\mu^{-} \mu^{+} \rightarrow  W^{+}W^{-}) \times   Br(W^{+}\rightarrow \mu^{+}\nu) Br(W^{-} \rightarrow \bar{q}_{i}q_{j}).
\end{equation}
From the expressions of the differential cross-section \cite{pes}
\begin{equation}
\frac{d\sigma (\mu^{-} \mu^{+} \rightarrow  W^{+}W^{-})}{dcos\psi} = \frac{1}{32 \pi s} \frac{|\overrightarrow{k}_{1}|}{|\overrightarrow{p}_{1}|} |M_{fi}|^{2},
\end{equation}
where $\psi = (\overrightarrow{p}_{1}, \overrightarrow{k}_{1})$ is the scattering angle. The model parameters are chosen as $\xi = 1/6$ \cite{Ahmed2017}, $ m_{h}$ = 125 GeV, $m_{\phi}$ = 10 GeV \cite{giang2023}, $\kappa_{\gamma} = 0.982$, $\delta_{\gamma} = -0.022$, $\kappa_{Z} = 0.924$, $\delta_{Z} = -0.088$ \cite{navas}. The bounds on the anomalous $W^{-}W^{+}\gamma$ and $W^{-}W^{+}Z$ couplings are provided by the LEP, Tevatron and LHC experiments. To make the scattered particles be detected, the angle $\theta$ is cut from $10^{o}$ to $170^{o}$ \cite{yue, liu}. In this work, we have taken over initial beams polarizations at the muon collider. The observables considered below are obtained by integrating the differential cross section over the appropriate phase space region. Their dependence on \(\sqrt{s}\), the scattering angle, the beam polarizations, \(k/M_{Pl}\) couplings, \(\Lambda\) scale will then be used to assess the relative importance of the SM, lightest KK-graviton contributions. The first step of high energy muon collider at the center-of-mass energy 3 TeV, then energy upgrade has been discussed up to 10 TeV, and 14 TeV, respectively \cite{asadi, cap, SporKoksal2022, Accettura2023, liu}. The polarizations of initial beams are $(P_{\mu^{-}}, P_{\mu^{+}}) = (0.8, - 0.8)$ \cite{hagi}. The coupling parameters $k/M_{Pl}$ is chosen as 0.01, 0.05, and 0.1 \cite{CMSHighMassDilepton2018}. 
Using the branching ratio of W boson for decay channels in Ref.\cite{Zhang2026}, we give estimates in detail for the cross-sections as follows:\\
\hspace*{0.5cm} Initially, Fig.\ref{Fig.2} depicts the KK graviton mediated cross-section $\sigma_{G_1}$  as a function of the ultraviolet cutoff scale $\Lambda$ for three benchmark values of the coupling parameter: $k/M_{\text{Pl}} = 0.01$, $0.05$, and $0.1$, evaluated at a fixed center-of-mass energy $\sqrt{s} = 10\text{ TeV}$ with polarized beams $(P_{\mu^-}, P_{\mu^+}) = (0.8, -0.8)$. Here, the $\mu^+\mu^- \to W^+W^- \to \mu^+\nu\bar{u}d$ channel is presented as a representative case for all six hadronic final states ($\bar{u}d$, $\bar{c}s$, $\bar{u}s$, $\bar{c}d$, $\bar{c}b$, and $\bar{u}b$). Since the kinematic dependence on $\Lambda$ is universal across these decay modes, the cross-sections for the remaining five channels exhibit identical functional profiles and can be directly inferred via overall rescaling by the corresponding CKM matrix elements $\vert{}V_{\bar{q}_{i}q_{j}}\vert{}^2$. Note that the lower cutoff of each curve on the horizontal axis is dictated by the experimental 95\% CL lower bounds on the KK-graviton mass $m_{G_1}$ established by the CMS Collaboration in Ref.\cite{CMSHighMassDilepton2021}. The representative final state $\mu^+\nu_\mu\bar{u}d$ is considered. The cross sections for the other hadronic decay channels exhibit the same qualitative dependence on $\Lambda$, differing only by the corresponding CKM factors. In particular, the resonance peaks occur at approximately $\Lambda\simeq 26~\mathrm{TeV}$ and $52~\mathrm{TeV}$ for $k/M_{\mathrm{Pl}}=0.1$ and $0.05$, respectively. The shift of the peak towards larger values of $\Lambda$ as $k/M_{\mathrm{Pl}}$ decreases is therefore a direct consequence of the KK-graviton mass relation. The lower endpoints of the curves are determined by the adopted experimental lower bounds on $m_{G_1}$, translated into constraints on $\Lambda$ for each value of $k/M_{\mathrm{Pl}}$. Above the resonance region, the cross section decreases as the interaction scale increases and the KK-graviton contribution becomes suppressed. In the large $\Lambda$ region, the relative ordering of the curves is also affected by the KK-graviton propagator: at a fixed value of $\Lambda$, a smaller $k/M_{\mathrm{Pl}}$ corresponds to a lighter KK-graviton, which can reduce the propagator suppression. Thus, the dependence on $k/M_{\mathrm{Pl}}$ is determined by the combined effects of the interaction strength and the propagator. These results illustrate the resonant enhancement of the spin-2 contribution when the KK-graviton mass lies within the kinematic reach of the collider. They also show that the resonance position provides a direct way to probe the relation between the RS parameters. The size of the isolated KK-graviton contribution should nevertheless be distinguished from the total production rate, which also contains the dominant SM electroweak contribution.

\begin{figure}[!htb] 
\begin{center}
    \begin{tabular}{ccc}
        \includegraphics[width=5.5cm, height= 4.5cm]{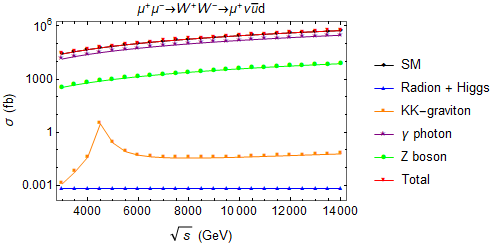} &
        \includegraphics[width=5.5cm, height= 4.5cm]{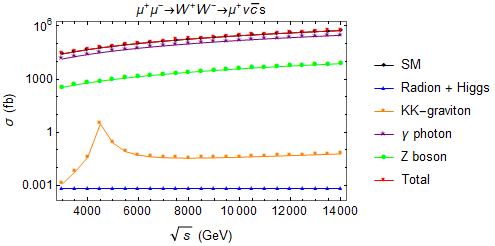} & 
         \includegraphics[width=5.5cm, height= 4.5cm]{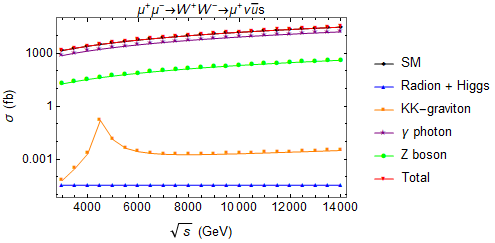}\\
        \includegraphics[width=5.5cm, height= 4.5cm]{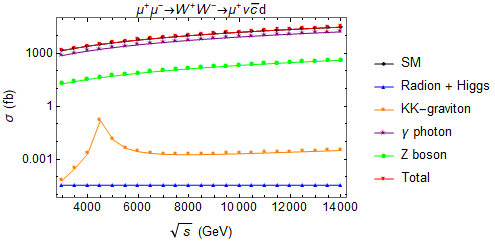} &
        \includegraphics[width=5.5cm, height= 4.5cm]{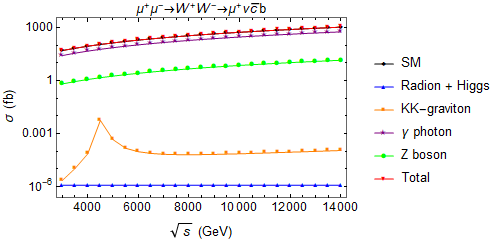} & 
         \includegraphics[width=5.5cm, height= 4.5cm]{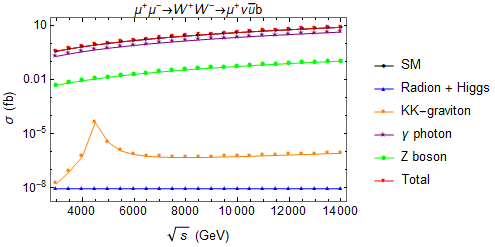}
            \end{tabular}
    \caption{\label{Fig.3}  The total cross-sections depend on the center-of-mass energy $\sqrt{s}$. The parameters are chosen as $\kappa_{\gamma} = 0.982$, $\delta_{\gamma} = -0.022$, $\kappa_{Z} = 0.924$, $\delta_{Z} = -0.088$,  $(P_{\mu^{-}}, P_{\mu^{+}}) = (0.8, - 0.8)$, $k/M_{\mathrm{Pl}} = 0.1$. } 
    \end{center}
\end{figure}

 \hspace*{0.5cm} Next, Fig.\ref{Fig.3} illustrates the dependence of the cross-sections $\sigma$ on the center-of-mass energy $\sqrt{s}$, spanning from $3\text{ TeV}$ to $14\text{ TeV}$, for the six exclusive decay channels $\mu^+\mu^- \to W^+W^- \to \mu^+\nu \bar{q}_{i}q_{j}$ ($\bar{u}d$, $\bar{c}s$, $\bar{u}s$, $\bar{c}d$, $\bar{c}b$, and $\bar{u}b$). The polarizations of initial beams are $(P_{\mu^{-}}, P_{\mu^{+}}) = (0.8, - 0.8)$ \cite{hagi}. The parameters are chosen as $\kappa_{\gamma} = 0.982$, $\delta_{\gamma} = -0.022$, $\kappa_{Z} = 0.924$, $\delta_{Z} = -0.088$ \cite{navas}. The individual curves are shown to illustrate the relative magnitudes of the corresponding contributions, whereas the total cross section is obtained from the complete amplitude, including all relevant interference terms. Here, $\sigma_\gamma$ and $\sigma_Z$ denote the cross sections obtained by considering the anomalous
$WW\gamma$ and $WWZ$ interactions, respectively. The total cross-section (red curve) is overwhelmingly governed by the SM background (black curve), which increases monotonically with $\sqrt{s}$. Decomposing the SM contributions reveals that the $\gamma$-exchange channel (purple curve) provides the primary contribution across the entire energy spectrum, lying approximately one order of magnitude above the $Z$-boson mediated process (green curve).  In contrast to the smooth scaling of the gauge bosons, the KK-graviton exchange (orange curve) displays a sharp resonance peak centered at $\sqrt{s}  \approx 4.59\text{ TeV}$. The KK-graviton contribution increases sharply as the collision energy approaches the resonance and decreases rapidly beyond the resonant region. At higher energies, it develops a much smoother dependence on $\sqrt{s}$. Although the resonant peak is considerably smaller than the dominant SM contribution in the inclusive rate, its localized structure provides a characteristic signature of the spin-2 mediator. In contrast, the combined radion-Higgs contribution remains strongly suppressed throughout the considered energy range, being approximately six to seven orders of magnitude below the total cross section for the benchmark parameters adopted here. Its effect on the inclusive production rate is therefore negligible in this particular scenario. The six panels also exhibit a clear hierarchy among the final states. The $\bar{u}d$ and $\bar{c}s$ channels have the largest cross-sections, followed by the Cabibbo-suppressed $\bar{u}s$ and $\bar{c}d$ modes. The channels involving a bottom quark are further suppressed, with the $\bar{u}b$ channel yielding the smallest cross-section. This hierarchy is mainly determined by the corresponding CKM matrix elements entering the hadronic $W$-boson decay. Since the production dynamics of the $W^+W^-$ pair is common to all six channels, the different panels exhibit similar energy dependent structures, while their overall normalizations differ according to the CKM factors. The comparison between the individual contributions and the total cross-section further indicates that the NP effects considered here do not produce a large modification of the inclusive rate over most of the energy range. The KK-graviton contribution is most prominent near its resonance, whereas the radion-Higgs contribution remains highly suppressed. The anomalous gauge interactions provide the larger deviations among the NP contributions in the benchmark scenarios considered. These features motivate a complementary investigation of beam polarization and angular observables, which may reveal effects that are less apparent in the inclusive cross-section.

\begin{figure}[!htb] 
\begin{center}
    \begin{tabular}{ccc}
        \includegraphics[width=5.5cm, height= 4.5cm]{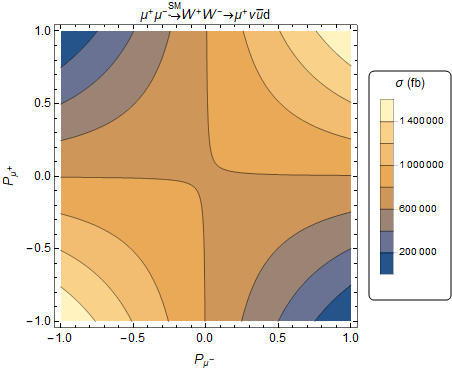} &
        \includegraphics[width=5.5cm, height= 4.5cm]{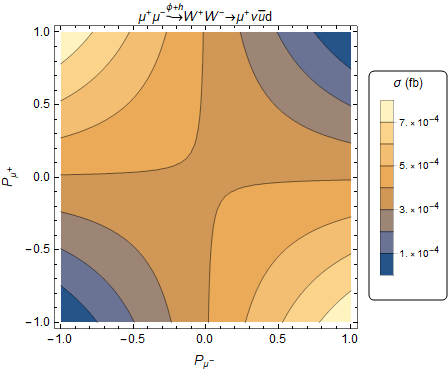} & 
         \includegraphics[width=5.5cm, height= 4.5cm]{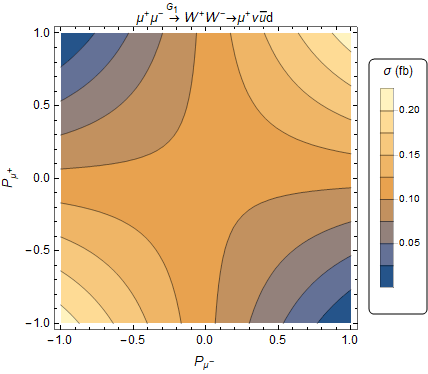}\\
        \includegraphics[width=5.5cm, height= 4.5cm]{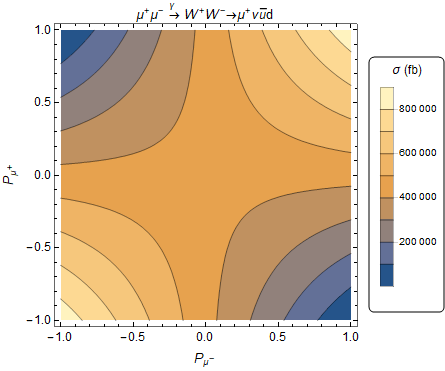} &
        \includegraphics[width=5.5cm, height= 4.5cm]{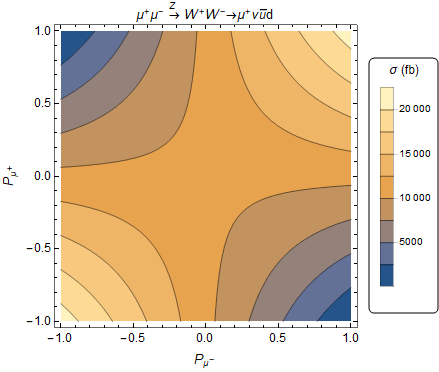} & 
         \includegraphics[width=5.5cm, height= 4.5cm]{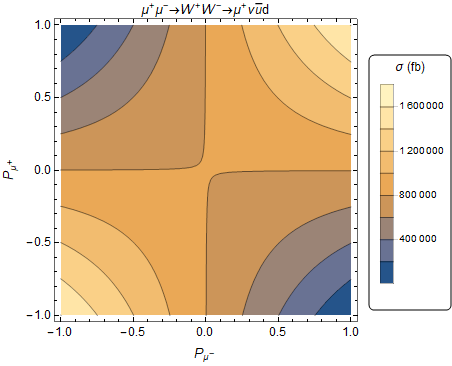}
    \end{tabular}
    \caption{\label{Fig.4}  The total cross-sections depend on the polarization coefficients ($P_{\mu^{-}}, P_{\mu^{+}}$). The parameters are chosen as in Fig.\ref{Fig.3}.} 
    \end{center}
\end{figure}

 \hspace*{0.5cm} Fig.\ref{Fig.4} displays the dependence of the cross-section $\sigma$ on the $(P_{\mu^-}, P_{\mu^+})$ beam polarization plane for the representative $\mu^+\mu^- \to W^+W^- \to \mu^+\nu\bar{u}d$ process. The model parameters are chosen as Fig.\ref{Fig.3} and the center-of-mass energy is taken by $\sqrt{s} = 10\text{ TeV}$. The SM background (top-left), its individual $\gamma$ (bottom-left) and $Z$ (bottom-middle) exchanges, as well as the spin-2 KK-graviton contribution (top-right), all exhibit identical hyperbolic contour symmetries. The SM contribution, the individual gauge contributions, and the KK-graviton contribution exhibit similar polarization patterns. Their cross sections are enhanced in the same sign polarization regions, particularly near $(P_{\mu^-},P_{\mu^+})=(1,1)$ and $(-1,-1)$. This behavior reflects the helicity structure of the vector and tensor interactions in the high energy regime. In contrast, the radion-Higgs contribution exhibits a complementary polarization dependence. Its cross-section is enhanced in the opposite sign polarization regions, especially near $(P_{\mu^-},P_{\mu^+})=(1,-1)$ and $(-1,1)$. This difference originates from the distinct helicity structure of the scalar interaction compared with the vector and tensor contributions. Consequently, changing the initial beam polarizations provides a way to modify the relative importance of the scalar contribution with respect to the dominant electroweak background. The polarization dependence of the total cross section is primarily governed by the SM gauge contribution. In particular, the largest total rates occur in the same sign polarization regions, where the gauge mediated production is enhanced. Conversely, the opposite sign polarization configurations strongly suppress the gauge contribution and make the scalar contribution relatively more important. For example, the configuration $(P_{\mu^-},P_{\mu^+})=(0.8,-0.8)$ provides a compromise between suppressing the dominant gauge contribution and retaining a sizable event sample. It is important to distinguish the relative enhancement of a NP contribution from the absolute sensitivity to that contribution. Although the scalar contribution becomes relatively more prominent when the gauge contribution is suppressed, its absolute cross-section remains small for the benchmark parameters considered. Therefore, the polarization configuration that maximizes the relative scalar contribution is not necessarily the one that optimizes the statistical sensitivity. A quantitative assessment must also account for the expected event yield and the associated experimental uncertainties. Since the initial state helicity structure is independent of the quark flavor in the subsequent $W$ boson decay, the qualitative polarization patterns are expected to be common to all six hadronic channels. Their absolute cross sections are rescaled by the corresponding CKM factors.

  \hspace*{0.5cm} Table \ref{tab1} provides a comprehensive breakdown of the individual and total cross-sections across distinct propagator channels, namely SM ($\sigma_{\text{SM}}$), radion–Higgs mixing ($\sigma_{\phi+h}$), first KK-graviton ($\sigma_{G_1}$), and anomalous triple gauge couplings ($\sigma_{\gamma}$ via $WW\gamma$ and $\sigma_{Z}$ via $WWZ$), evaluated at center-of-mass energies $\sqrt{s} = 3, 10,$ and $14\text{ TeV}$ for the six semileptonic final states under four beam polarization configurations. The model parameters are chosen as Fig.\ref{Fig.3}. The results confirm the CKM hierarchy observed in Fig.\ref{Fig.3}. The $\bar{u}d$ and $\bar{c}s$ channels provide the largest cross sections, whereas the $\bar{u}s$ and $\bar{c}d$ channels are suppressed. The $\bar{c}b$ and particularly the $\bar{u}b$ modes yield substantially smaller rates. A clear dependence on the beam polarization is also observed. For $(P_{\mu^-}, P_{\mu^+})=(1,-1)$, the SM gauge contribution and the anomalous gauge contributions vanish in the adopted helicity configuration. The remaining total cross section is therefore determined predominantly by the radion-Higgs contribution, while the KK-graviton contribution is much smaller. For the other polarization configurations, the gauge-mediated contributions become nonzero and rapidly dominate the total rate. In particular, the total cross section is largest for $(P_{\mu^-},P_{\mu^+})=(1,1)$, where the scalar contribution vanishes in the adopted setup.
The table also shows that the individual anomalous $WW\gamma$ contribution is substantially larger than the corresponding $WWZ$ contribution. For the benchmark considered, their relative magnitudes are approximately characterized by a factor of $40$ in favor of the $WW\gamma$ contribution. This indicates that the sensitivity to the photon-associated anomalous couplings is expected to be stronger than that to the corresponding $Z$-associated couplings, although the actual constraints also depend on interference with the SM amplitude. The individual columns in Table \ref{tab1} should be interpreted as results obtained by considering the corresponding contributions separately. They are not additive components of the total cross section. The total result is calculated from the complete amplitude and includes the relevant interference effects. This distinction is important because the total cross section cannot, in general, be reconstructed by simply summing the individual entries in the table.


 \setlength{\tabcolsep}{2.5pt}
 \begin{longtable}{|c|c|c|c|c|c|c|c|}   
 	  	  \caption{ Some typical cross-section values across individual propagator channels: SM, radion–Higgs mixing, KK-graviton, and anomalous $WW\gamma$ and WWZ couplings.}
\label{tab1}\\ 	 
 	   	  \hline
   $(P_{\mu^{-}}, P_{\mu^{+}})$&  $\sqrt{s}$ &  $\sigma_{SM}$  & $\sigma_{\phi + h}$ &$\sigma_{G_{1}}$  &   $\sigma_{\gamma}$  & $\sigma_{Z}$  & $\sigma_{total}$  \\
& (TeV) & (fb) & (fb) & (fb) & (fb) & (fb) & (fb)\\
	\hline 
\endfirsthead
\multicolumn{8}{c}%
{{\tablename\ \thetable{} -- continued from previous page}} \\
\hline
 $(P_{\mu^{-}}, P_{\mu^{+}})$&  $\sqrt{s}$ &  $\sigma_{SM}$  & $\sigma_{\phi + h}$ &$\sigma_{G_{1}}$  &   $\sigma_{\gamma}$  & $\sigma_{Z}$  & $\sigma_{total}$\\
& (TeV) & (fb) & (fb) & (fb) & (fb) & (fb) & (fb)\\
\hline
\endhead

\hline
\multicolumn{8}{r}{{Continued on next page}} \\
\endfoot

\hline
\endlastfoot

 	   	  \multicolumn{8}{|c|}{ Final state: $\mu^{+} \nu \overline{u}d$ }\\
 	   	  \cline{1-8}
 				 \multirow{3}{*}{(1, -1)} & 3 &0 &7.855 $\times 10^{-4}$   &2.731 $\times 10^{-12}$ &0 &0 &7.856 $\times 10^{-4}$  \\
& 10 &0 &7.8611 $\times 10^{-4}$ &3.385 $\times 10^{-10}$ & 0&0 &7.872 $\times 10^{-4}$  \\
& 14&0 &7.8614$\times 10^{-4}$ &1.301$\times 10^{-9}$ &0 &0 &7.882 $\times 10^{-4}$ \\
\cline{1-8}

 \multirow{3}{*}{(0.8, -0.8)} &3 &2.662 $\times 10^{4}$ &6.441 $\times 10^{-4}$ &1.202 $\times 10^{-3}$ & 1.392 $\times 10^{4}$&3.439 $\times 10^{2}$ & 2.684$\times 10^{4}$\\
&10 &2.863 $\times 10^{5}$ &6.4462 $\times 10^{-4}$ &3.848$\times 10^{-2}$ &1.556$\times 10^{5}$ &3.837 $\times 10^{3}$ &2.886$\times 10^{5}$ \\
&14 &5.602$\times 10^{5}$ &6.4464$\times 10^{-4}$ &5.899$\times 10^{-2}$ &3.051$\times 10^{5}$ &7.523 $\times 10^{3}$ &5.648 $\times 10^{5}$  \\
\hline
 \multirow{3}{*}{(0.6, -0.6)} &3 &4.7323$\times 10^{3}$ &5.342$\times 10^{-4}$ &2.137$\times 10^{-3}$ & 2.474$\times 10^{4}$& 6.114 $\times 10^{2}$&4.771 $\times 10^{4}$\\
& 10 &5.089$\times 10^{5}$ &5.3456$\times 10^{-4}$ &6.842$\times 10^{-2}$ &2.767$\times 10^{5}$ &6.822$\times 10^{3}$ &5.131$\times 10^{5}$  \\
& 14 &9.9591$\times 10^{5}$ &5.3458$\times 10^{-4}$ & 1.049$\times 10^{-1}$&5.424$\times 10^{5}$ &1.3375$\times 10^{4}$ &1.004 $\times 10^{6}$\\
\hline
 \multirow{3}{*}{(1, 1)} & 3 &1.479$\times 10^{5}$& 0& 6.677$\times 10^{-3}$& 7.731$\times 10^{4}$& 1.910$\times 10^{3}$&1.491$\times 10^{5}$\\
& 10 &1.590 $\times 10^{6}$ & 0&2.138$\times 10^{-1}$ &8.645$\times 10^{5}$ & 2.132$\times 10^{4}$& 1.604$\times 10^{6}$\\
& 14 &3.112 $\times 10^{6}$ &0 &3.278$\times 10^{-1}$ &1.695 $\times 10^{6}$ &4.179$\times 10^{4}$ & 3.138$\times 10^{6}$ \\
\hline

  \multicolumn{8}{|c|}{ Final state: $\mu^{+} \nu \overline{c}s$ }\\
 	   	  \cline{1-8}
 	 				 \multirow{3}{*}{(1, -1)} & 3 &0 &7.831$\times 10^{-4}$ &2.7222$\times 10^{-12}$ &0 &0 &7.832$\times 10^{-4}$  \\
& 10 &0 &7.836$\times 10^{-4}$ &3.3738$\times 10^{-10}$ & 0&0 &7.847$\times 10^{-4}$ \\
& 14&0 &7.837$\times 10^{-4}$ &1.2963 $\times 10^{-9}$ &0 &0 &7.857$\times 10^{-4}$\\
\cline{1-8}

 \multirow{3}{*}{(0.8, -0.8)} &3 &2.654$\times 10^{4}$ &6.421$\times 10^{-4}$ & 1.198$\times 10^{-3}$&1.387$\times 10^{4}$ &3.428 $\times 10^{2}$ &2.675$\times 10^{4}$ \\
&10 &2.854$\times 10^{5}$ &6.4259$\times 10^{-4}$ &3.836$\times 10^{-2}$ &1.551$\times 10^{5}$ &3.825$\times 10^{3}$ &2.877$\times 10^{5}$ \\
&14&5.584$\times 10^{5}$ &6.4261 $\times 10^{-4}$&5.881$\times 10^{-2}$ & 3.041$\times 10^{5}$&7.499$\times 10^{3}$ &  5.630$\times 10^{5}$\\
\hline
 \multirow{3}{*}{(0.6, -0.6)} &3 &4.717$\times 10^{4}$ & 5.325$\times 10^{-4}$&2.130$\times 10^{-3}$ &2.466$\times 10^{4}$ & 6.094$\times 10^{2}$&4.756$\times 10^{4}$\\
& 10 &5.073$\times 10^{5}$ & 5.3288$\times 10^{-4}$&6.820 $\times 10^{-2}$ &2.758$\times 10^{5}$ & 6.801$\times 10^{3}$& 5.115$\times 10^{5}$ \\
& 14&9.928$\times 10^{5}$ & 5.3290$\times 10^{-4}$&1.045$\times 10^{-1}$ & 5.407$\times 10^{5}$&1.333$\times 10^{4}$ & 1.001$\times 10^{6}$\\
\hline
 \multirow{3}{*}{(1, 1)} & 3 &1.474$\times 10^{5}$&0 & 6.656$\times 10^{-3}$& 7.707$\times 10^{4}$&1.904$\times 10^{3}$ &1.486$\times 10^{5}$\\
& 10 &1.585$\times 10^{6}$ &0 &2.131$\times 10^{-1}$ & 8.618$\times 10^{5}$&2.125$\times 10^{4}$ &1.598$\times 10^{6}$ \\
& 14&3.102 $\times 10^{6}$&0 &3.267$\times 10^{-1}$ &1.690$\times 10^{6}$  &4.166$\times 10^{4}$ & 3.128$\times 10^{6}$  \\
\hline
  \multicolumn{8}{|c|}{ Final state: $\mu^{+} \nu \overline{u}s$ }\\
 	   	  \cline{1-8}
 	 			 \multirow{3}{*}{(1, -1)} & 3 &0 &4.199$\times 10^{-5}$ &1.459$\times 10^{-13}$ &0 & 0&4.199$\times 10^{-5}$  \\
& 10 &0 &4.2025$\times 10^{-5}$ & 1.809 $\times 10^{-11}$& 0&0 &4.208$\times 10^{-5}$ \\
& 14 &0 &4.2026$\times 10^{-5}$ &6.952$\times 10^{-11}$ &0 &0 &4.214$\times 10^{-5}$\\
\cline{1-8}

 \multirow{3}{*}{(0.8, -0.8)} &3 &1.423$\times 10^{3}$ &3.443$\times 10^{-5}$ &6.425$\times 10^{-5}$ & 7.439$\times 10^{2}$&1.838$\times 10^{1}$ &1.435$\times 10^{3}$ \\
&10 & 1.530$\times 10^{4}$& 3.4461$\times 10^{-5}$&2.057$\times 10^{-3}$ &8.319$\times 10^{3}$ & 2.052$\times 10^{2}$&1.543$\times 10^{4}$ \\
&14& 2.995$\times 10^{4}$& 3.4462$\times 10^{-5}$& 3.154$\times 10^{-3}$&1.631$\times 10^{4}$ & 4.022$\times 10^{2}$& 3.019$\times 10^{4}$ \\
\hline
 \multirow{3}{*}{(0.6, -0.6)} &3 &2.529$\times 10^{3}$ &2.8556$\times 10^{-5}$&1.142$\times 10^{-4}$ &1.322$\times 10^{3}$ &3.268$\times 10^{1}$ &2.551$\times 10^{3}$\\
& 10 &2.721$\times 10^{4}$ &2.8577$\times 10^{-5}$ &3.657$\times 10^{-3}$ &1.479$\times 10^{4}$ &3.647$\times 10^{2}$& 2.743$\times 10^{4}$ \\
& 14 &5.324$\times 10^{4}$ &2.8578$\times 10^{-5}$ &5.606$\times 10^{-3}$ &2.899$\times 10^{4}$ &7.150$\times 10^{2}$ &5.368$\times 10^{4}$ \\
\hline
 \multirow{3}{*}{(1, 1)} & 3 &7.906$\times 10^{3}$&0 &3.569$\times 10^{-4}$ &4.133$\times 10^{3}$ & 1.021$\times 10^{2}$&7.970$\times 10^{3}$\\
& 10 &8.502$\times 10^{4}$ &0 &1.143$\times 10^{-2}$ &4.622$\times 10^{4}$ & 1.139$\times 10^{3}$&8.572$\times 10^{4}$ \\
& 14&1.664$\times 10^{5}$ &0 &1.752$\times 10^{-2}$ &9.062$\times 10^{4}$ &2.234$\times 10^{3}$ & 1.677$\times 10^{5}$  \\
\hline


  \multicolumn{8}{|c|}{ Final state: $\mu^{+} \nu \overline{c}d$ }\\
 	   	  \cline{1-8}
 \multirow{3}{*}{(1, -1)} & 3 &0 &4.199 $\times 10^{-5}$ &1.460$\times 10^{-13}$ &0 & 0&4.1998 $\times 10^{-5}$  \\
& 10 &0 &4.2025 $\times 10^{-5}$ & 1.8093 $\times 10^{-11}$& 0&0 &4.2080 $\times 10^{-5}$ \\
& 14 &0 &4.2027 $\times 10^{-5}$ &6.95192$\times 10^{-11}$ &0 &0 &4.2135 $\times 10^{-5}$\\
\cline{1-8}

 \multirow{3}{*}{(0.8, -0.8)} &3 &1.423 $\times 10^{3}$ &3.4435 $\times 10^{-5}$ &6.425 $\times 10^{-5}$ &7.439 $\times 10^{2}$ & 1.838 $\times 10^{1}$& 1.435 $\times 10^{3}$\\
&10 &1.5304 $\times 10^{4}$ &3.4461 $\times 10^{-5}$ & 2.057 $\times 10^{-3}$&8.319 $\times 10^{3}$ &2.052  $\times 10^{2}$&1.5430 $\times 10^{4}$ \\
&14&2.9948 $\times 10^{4}$ &3.4462 $\times 10^{-5}$ & 3.154 $\times 10^{-3}$& 1.631 $\times 10^{4}$&4.022$\times 10^{2}$ &3.0194 $\times 10^{4}$  \\
\cline{1-8}
 \multirow{3}{*}{(0.6, -0.6)} &3 &2.5298 $\times 10^{3}$ &2.8556 $\times 10^{-5}$ &1.1422 $\times 10^{-4}$ & 1.323 $\times 10^{3}$&3.268 $\times 10^{1}$ &2.551 $\times 10^{3}$\\
& 10& 2.721 $\times 10^{4}$&2.8577 $\times 10^{-5}$ & 3.657 $\times 10^{-3}$&1.4789 $\times 10^{4}$ &3.647 $\times 10^{2}$ & 2.743 $\times 10^{4}$ \\
& 14 &5.324 $\times 10^{4}$&2.8578 $\times 10^{-5}$ &5.606 $\times 10^{-3}$ & 2.899 $\times 10^{4}$&7.150 $\times 10^{2}$ &5.368 $\times 10^{4}$ \\
\hline
 \multirow{3}{*}{(1, 1)} & 3 &7.906 $\times 10^{3}$&0 &3.569 $\times 10^{-4}$ &4.133 $\times 10^{3}$ & 1.021 $\times 10^{2}$&7.970 $\times 10^{3}$\\
& 10 &8.502 $\times 10^{4}$ &0 &1.143 $\times 10^{-2}$ &4.622 $\times 10^{4}$ & 1.139 $\times 10^{3}$&8.572 $\times 10^{4}$ \\
& 14&1.664 $\times 10^{5}$ &0 &1.752 $\times 10^{-2}$ &9.062 $\times 10^{4}$&2.234 $\times 10^{3}$ & 1.677 $\times 10^{5}$  \\
\hline
  \multicolumn{8}{|c|}{ Final state: $\mu^{+} \nu \overline{c}b$ }\\
 	   	  \cline{1-8}
 \multirow{3}{*}{(1, -1)} & 3 &0 &1.4574$\times 10^{-6}$ &5.066$\times 10^{-15}$ &0 &0 &1.4576$\times 10^{-6}$  \\
& 10 &0 & 1.4585$\times 10^{-6}$&6.279$\times 10^{-13}$ &0 &0 &1.4604 $\times 10^{-6}$\\
& 14&0 &1.4586$\times 10^{-6}$ &2.413$\times 10^{-12}$ &0 &0 &1.4623$\times 10^{-6}$\\
\cline{1-8}
 \multirow{3}{*}{(0.8, -0.8)} &3 &4.939 $\times 10^{1}$ &1.1951$\times 10^{-6}$ &2.230$\times 10^{-6}$ &2.582 $\times 10^{1}$ &0.638 & 4.979 $\times 10^{1}$\\
&10&5.311 $\times 10^{2}$ &1.1959$\times 10^{-6}$ &7.140 $\times 10^{-5}$ & 2.887 $\times 10^{2}$&7.1201 &5.355 $\times 10^{2}$ \\
&14& 1.039 $\times 10^{3}$&1.1960$\times 10^{-6}$ &1.094 $\times 10^{-4}$ &5.661 $\times 10^{2}$ &1.396 $\times 10^{1}$ &  1.048 $\times 10^{3}$\\
\hline
 \multirow{3}{*}{(0.6, -0.6)} &3 &8.780 $\times 10^{1}$ &9.9107 $\times 10^{-7}$&3.964$\times 10^{-6}$ &4.590 $\times 10^{1}$ & 1.134&8.852 $\times 10^{1}$\\
& 10 &9.442 $\times 10^{2}$ &9.9179$\times 10^{-7}$ &1.269 $\times 10^{-4}$ &5.133 $\times 10^{2}$ &1.266 $\times 10^{1}$ &9.520 $\times 10^{2}$  \\
& 14&1.848 $\times 10^{3}$ &9.9182$\times 10^{-7}$ &1.946$\times 10^{-4}$ &1.006 $\times 10^{3}$ &2.481 $\times 10^{1}$ &1.863 $\times 10^{3}$ \\
\hline
 \multirow{3}{*}{(1, 1)} & 3 &2.744 $\times 10^{2}$&0 &1.239 $\times 10^{-5}$ & 1.434 $\times 10^{2}$& 3.545&2.766 $\times 10^{2}$\\
& 10 &2.951 $\times 10^{3}$&0 &3.967 $\times 10^{-4}$ &1.604 $\times 10^{3}$ & 3.956 $\times 10^{1}$&2.975 $\times 10^{3}$ \\
& 14&5.774 $\times 10^{3}$&0 &6.081 $\times 10^{-4}$& 3.145 $\times 10^{3}$&7.755 $\times 10^{1}$ & 5.822 $\times 10^{3}$  \\
\hline
  \multicolumn{8}{|c|}{ Final state: $\mu^{+} \nu \overline{u}b$ }\\
 	   	  \cline{1-8}
 	 				 \multirow{3}{*}{(1, -1)} & 3 &0 &1.1116$\times 10^{-8}$ &3.864 $\times 10^{-17}$ &0 &0 & 1.1117$\times 10^{-8}$  \\
&10 &0 &1.1124$\times 10^{-8}$  &4.789$\times 10^{-15}$  &0 &0 &1.1139$\times 10^{-8}$ \\
& 14&0 &1.1125$\times 10^{-8}$  &1.840$\times 10^{-14}$  &0 &0 &1.1154$\times 10^{-8}$ \\
\cline{1-8}

 \multirow{3}{*}{(0.8, -0.8)} &3 &0.377 &9.1152 $\times 10^{-9}$&1.701$\times 10^{-8}$ &0.197&0.005 &0.379 \\
&10&4.051 &9.1219$\times 10^{-9}$ &5.446$\times 10^{-7}$ &2.202 &0.054 &4.084 \\
&14 &7.927 &9.1222$\times 10^{-9}$ &8.348$\times 10^{-7}$ &4.317 &0.106 &7.992  \\
\hline
 \multirow{3}{*}{(0.6, -0.6)} &3 &0.669 &7.559$\times 10^{-9}$ &3.023 $\times 10^{-8}$&0.350 &0.008 &0.675\\
& 10&7.202 &7.564 $\times 10^{-9}$&9.681 $\times 10^{-7}$& 3.915& 0.096&7.261  \\
& 14& 1.409 $\times 10^{1}$&7.565$\times 10^{-9}$ &1.484 $\times 10^{-6}$&7.675 &0.189 & 1.421 $\times 10^{1}$\\
\hline
 \multirow{3}{*}{(1, 1)} & 3 &2.092&0 &9.448$\times 10^{-8}$ &1.094 &0.027 &2.109\\
& 10 &2.251$\times 10^{1}$ & 0& 3.025 $\times 10^{-6}$&1.223 $\times 10^{1}$ &0.302 & 2.269$\times 10^{1}$\\
& 14&4.404$\times 10^{1}$ &0 &4.638 $\times 10^{-6}$ &2.399$\times 10^{1}$ & 0.591& 4.440$\times 10^{1}$  \\
\hline
  \end{longtable}

\hspace*{1cm}The expected event yields corresponding to the cross-sections in Table \ref{tab1} are presented in Table \ref{tab2}. The benchmark integrated luminosities are taken to be $1$, $10$, and $20 \mathrm{ab}^{-1}$ at $\sqrt{s}=3$, $10$, and $14 \mathrm{TeV}$, respectively. As expected, the event yields increase with both the collision energy and the integrated luminosity. The largest samples are obtained in the CKM-favored $\bar{u}d$ and $\bar{c}s$ channels, whereas the $\bar{u}b$ channel provides the smallest event sample. The influence of the beam polarization is particularly evident in the event yields. For $(P_{\mu^-},P_{\mu^+})=(1,-1)$, the SM event yield vanishes because the corresponding gauge mediated contribution is absent in the adopted helicity configuration. The remaining total yield is consequently very small. At $\sqrt{s}=14 \mathrm{TeV}$, for example, the expected total yields in the $\bar{u}d$ and $\bar{c}s$ channels are approximately $15.764$ and $15.714$ events, respectively. For the CKM suppressed channels, the corresponding yields are much smaller and can be substantially below one event. By contrast, the same sign polarization configuration $(1,1)$ produces much larger event samples because of the enhanced gauge mediated cross-section. At $\sqrt{s}=14 \mathrm{TeV}$, the expected total yields reach approximately $6.276\times10^{10}$ and $6.256\times10^{10}$ events in the $\bar{u}d$ and $\bar{c}s$ channels, respectively. The large difference between the event yields in the two extreme polarization configurations illustrates the importance of beam polarization in determining the available statistics. Although the event yields increase substantially with energy, the relative NP contribution does not necessarily increase at the same rate. The event yield is determined by the absolute cross-section and integrated luminosity, whereas the sensitivity to a deviation from the SM also depends on the relative size of that deviation and the total uncertainty. Moreover, the numbers in Table \ref{tab2} are theoretical expected yields before detector level effects. They do not include geometrical acceptance, reconstruction and identification efficiencies, trigger requirements, or additional experimental backgrounds. They should therefore not be interpreted as the number of experimentally observed events.

 \begin{longtable}{|c|c|c|c|}   
 	  	  \caption{\label{tab2} Expected number of events $N_{\text{SM}}$ and $N_{\text{Total}}$ for the semi-leptonic processes $\mu^+\mu^- \to W^+W^- \to \mu^+\nu \bar{q}_{i}{q}_j$ ($\bar{q}_i q_j = \bar{u}d, \bar{c}s, \bar{u}s, \bar{c}d, \bar{c}b, \bar{u}b$) at $\sqrt{s} = 3, 10,$ and $14\text{ TeV}$ with integrated luminosities of $\mathcal{L}_{\text{int}} = 1, 10,$ and $20\text{ ab}^{-1}$, respectively, using the benchmark parameters from Table \ref{tab1}.}\\
 	  \hline
  $(P_{\mu^{-}}, P_{\mu^{+}})$  & $\sqrt{s}$ (TeV) & $N_{SM}$  & $N_{Total}$  \\
	\hline 
\endfirsthead
\multicolumn{4}{c}%
{{\tablename\ \thetable{} -- continued from previous page}} \\
\hline
$(P_{\mu^{-}}, P_{\mu^{+}})$  & $\sqrt{s}$ (TeV) & $N_{SM}$  & $N_{Total}$  \\
\hline
\endhead

\hline
\multicolumn{4}{r}{{Continued on next page}} \\
\endfoot

\hline
\endlastfoot

 	   	  \multicolumn{4}{|c|}{ Final state: $\mu^{+} \nu \overline{u}d$ }\\
 	   	  \cline{1-4}	   	  	
 	  	
 &	3 &0 &0.7856   \\
				(1, -1)	&10 &0&7.872 \\		
						&14 &0&15.764 \\		
			\hline
			&	3 &2.662 $\times 10^{7}$&2.694 $\times 10^{7}$  \\
			(0.8, -0.8) 		&10 &2.862$\times 10^{9}$ &2.886$\times 10^{9}$  \\		
						&14 &1.121 $\times 10^{10}$&1.129$\times 10^{10}$ \\		
			\hline
			 &	3 &4.732$\times 10^{7}$ & 4.771$\times 10^{7}$  \\
					(0.6, -0.6) &10 &5.089$\times 10^{9}$ & 5.131$\times 10^{9}$ \\		
						&14 &1.992$\times 10^{10}$ &2.008$\times 10^{10}$ \\		
						\hline
			&	3 & 1.479$\times 10^{8}$& 1.491$\times 10^{8}$ \\
			(1, 1) 		&10 &1.590$\times 10^{10}$  &1.604$\times 10^{10}$  \\		
						&14 &6.224$\times 10^{10}$&6.276$\times 10^{10}$  \\		
			\hline
  \multicolumn{4}{|c|}{ Final state: $\mu^{+} \nu \overline{c}s$ }\\
 	   	  \cline{1-4}	   	  	
 	  	
 &	3 & 0& 0.783  \\
				(1, -1)	&10 &0&7.847 \\		
						&14 &0&15.714 \\		
			\hline
			&	3 &2.654$\times 10^{7}$ &2.675$\times 10^{7}$  \\
			(0.8, -0.8) 		&10 &2.854$\times 10^{9}$ &2.877$\times 10^{9}$  \\		
						&14 &1.117$\times 10^{10}$&1.126$\times 10^{10}$ \\		
			\hline
			 &	3 & 4.717$\times 10^{7}$&4.756$\times 10^{7}$   \\
					(0.6, -0.6) &10 &5.073$\times 10^{9}$ & 5.115$\times 10^{9}$ \\		
						&14 & 1.986$\times 10^{10}$&2.002$\times 10^{10}$ \\		
						\hline
			&	3 & 1.474$\times 10^{8}$&1.486$\times 10^{8}$  \\
			(1, 1) 		&10 &1.585$\times 10^{10}$  &1.598$\times 10^{10}$  \\		
						&14 &6.205$\times 10^{10}$&6.256$\times 10^{10}$  \\		
			\hline
  \multicolumn{4}{|c|}{ Final state: $\mu^{+} \nu \overline{u}s$ }\\
 	   	  \cline{1-4}	   	  	
 	  	
 &	3 &0 & 0.042  \\
				(1, -1)	&10 &0&0.421 \\		
						&14 &0&0.843 \\		
			\hline
			&	3 &1.423$\times 10^{6}$ &1.435$\times 10^{6}$  \\
			(0.8, -0.8) 		&10 &1.530$\times 10^{8}$ &1.543$\times 10^{8}$  \\		
						&14 &5.989$\times 10^{8}$&6.039$\times 10^{8}$ \\		
			\hline
			 &	3 &2.529$\times 10^{6}$ & 2.551$\times 10^{6}$  \\
					(0.6, -0.6) &10 &2.721$\times 10^{8}$ &2.743$\times 10^{8}$  \\		
						&14 &1.065$\times 10^{9}$ &1.074$\times 10^{9}$ \\		
						\hline
			&	3 &7.906$\times 10^{6}$ & 7.970$\times 10^{6}$ \\
			(1, 1) 		&10 & 8.502$\times 10^{8}$ & 8.572$\times 10^{8}$ \\		
						&14 &3.328$\times 10^{9}$&3.355$\times 10^{9}$  \\		
			\hline
  \multicolumn{4}{|c|}{ Final state: $\mu^{+} \nu \overline{c}d$ }\\
 	   	  \cline{1-4}	   	  	
 	  	
  &	3 &0 & 0.042  \\
				(1, -1)	&10 &0&0.421 \\		
						&14 &0&0.843 \\		
			\hline
			&	3 &1.423$\times 10^{6}$ &1.435$\times 10^{6}$  \\
			(0.8, -0.8) 		&10 &1.530$\times 10^{8}$ &1.543$\times 10^{8}$  \\		
						&14 &5.989$\times 10^{8}$&6.039$\times 10^{8}$ \\		
			\hline
			 &	3 &2.529$\times 10^{6}$ & 2.551$\times 10^{6}$  \\
					(0.6, -0.6) &10 &2.721$\times 10^{8}$ &2.743$\times 10^{8}$  \\		
						&14 &1.065$\times 10^{9}$ &1.074$\times 10^{9}$ \\		
						\hline
			&	3 &7.906$\times 10^{6}$ & 7.970$\times 10^{6}$ \\
			(1, 1) 		&10 & 8.502$\times 10^{8}$ & 8.572$\times 10^{8}$ \\		
						&14 &3.328$\times 10^{9}$&3.355$\times 10^{9}$  \\	
			\hline
  \multicolumn{4}{|c|}{ Final state: $\mu^{+} \nu \overline{c}b$ }\\
 	   	  \cline{1-4}	   	  	
 	  	
 &	3 & 0& 0.00146  \\
				(1, -1)	&10 &0& 0.0146\\		
						&14 &0&0.0292 \\		
			\hline
			&	3 & 4.939$\times 10^{4}$& 4.979$\times 10^{4}$ \\
			(0.8, -0.8) 		&10 &5.311$\times 10^{6}$ &5.355$\times 10^{6}$  \\		
						&14 &2.079$\times 10^{7}$&2.096$\times 10^{7}$ \\		
			\hline
			 &	3 &8.780$\times 10^{4}$ & 8.852$\times 10^{4}$  \\
					(0.6, -0.6) &10 &9.442$\times 10^{6}$ & 9.520$\times 10^{6}$ \\		
						&14 &3.696$\times 10^{7}$ & 3.726$\times 10^{7}$\\		
						\hline
			&	3 &2.744$\times 10^{5}$ & 2.766$\times 10^{5}$ \\
			(1, 1) 		&10 & 2.951$\times 10^{7}$ & 2.975$\times 10^{7}$ \\		
						&14 &1.155$\times 10^{8}$&1.164$\times 10^{8}$  \\		
			\hline
  \multicolumn{4}{|c|}{ Final state: $\mu^{+} \nu \overline{u}b$ }\\
 	   	  \cline{1-4}	   	  	
 	  	
 &	3 &0 &  0.0000111 \\
				(1, -1)	&10 &0&0.000111 \\		
						&14 &0&0.000223 \\		
			\hline
			&	3 &3.767$\times 10^{2}$ & 3.798$\times 10^{2}$  \\
			(0.8, -0.8) 		&10 &4.051$\times 10^{4}$ &4.084$\times 10^{4}$  \\		
						&14 &1.585$\times 10^{5}$&1.598$\times 10^{5}$ \\		
			\hline
			 &	3 &6.697$\times 10^{2}$ & 6.751$\times 10^{2}$  \\
					(0.6, -0.6) &10 &7.202$\times 10^{4}$ &7.261$\times 10^{4}$  \\		
						&14 &2.819$\times 10^{5}$ &2.842$\times 10^{5}$ \\		
						\hline
			&	3 &2.093$\times 10^{3}$&2.109$\times 10^{3}$  \\
			(1, 1) 		&10 &2.251$\times 10^{5}$  &2.269$\times 10^{5}$  \\		
						&14 &8.808$\times 10^{5}$&8.881$\times 10^{5}$  \\		
			\hline
						 	   \end{longtable}

\hspace*{1cm} Table \ref{tab3} presents the forward-backward asymmetry $A_{\mathrm{FB}} =  (\sigma_F - \sigma_B)/(\sigma_F + \sigma_B)$ at $\sqrt{s}=10~\mathrm{TeV}$ for the four beam polarization configurations. For the three configurations in which the gauge mediated production is nonzero, the SM asymmetry remains tiny at $9.573\times10^{-7}$, whereas the total asymmetry reaches approximately $1.706\times10^{-4}$. The substantial difference between these values indicates that the NP contributions modify the angular distribution even when their effects on the inclusive cross-section are relatively small. The values of $A_{\mathrm{FB}}$ are identical for the three polarization configurations considered in the table. Within the present setup, this behavior follows from the fact that the polarization dependent factors multiply the forward and backward contributions by the same overall normalization, which cancels in the normalized asymmetry. Similarly, the CKM factors associated with the hadronic $W$ boson decay cancel between the numerator and denominator of $A_{\mathrm{FB}}$. Therefore, the predicted asymmetry is common to the six semileptonic final states. For the configuration $(P_{\mu^-},P_{\mu^+})=(1,-1)$, the SM gauge-mediated cross-section vanishes. In this case, the SM forward-backward asymmetry is undefined because both the forward and backward SM cross sections vanish. The dash in Table \ref{tab3} therefore denotes an undefined quantity rather than a zero value. The total asymmetry is zero because the surviving scalar contribution gives a forward-backward symmetric angular distribution in the considered setup.\\

  \begin{table}[!htb]
 	  	  \caption{\label{tab3} Forward–backward asymmetry $A_{\text{FB}}$ in the SM and the NP scenario for the semi-leptonic processes $\mu^+\mu^- \to W^+W^- \to \mu^+\nu \bar{q}_i q_j$ under four initial muon beam polarization configurations at $\sqrt{s} = 10\text{ TeV}$.}
 	  	   	  	  \vspace*{0.25cm}
 	  	\begin{center}
 	   	  \begin{tabular}{|c|c|c|}     	 
 	   	  \hline
$(P_{\mu^{-}}, P_{\mu^{+}})$  & \multicolumn{2}{|c|}{ $A_{FB}$ }  \\
\cline{2-3}
  &  SM & Total\\
	\hline 
(1, -1) &- &0\\
(0.8, -0.8) &9.573 $\times 10^{-7}$ &1.706 $\times 10^{-4}$\\
(0.6, -0.6) &9.573$\times 10^{-7}$ &1.706 $\times 10^{-4}$ \\
(1, 1) &9.573$\times 10^{-7}$ &1.706 $\times 10^{-4}$\\
\hline
						 	 \end{tabular}
    \end{center}
   \end{table}

\begin{figure}[!htb] 
\begin{center}
            \includegraphics[width=6.5cm, height= 4.5cm]{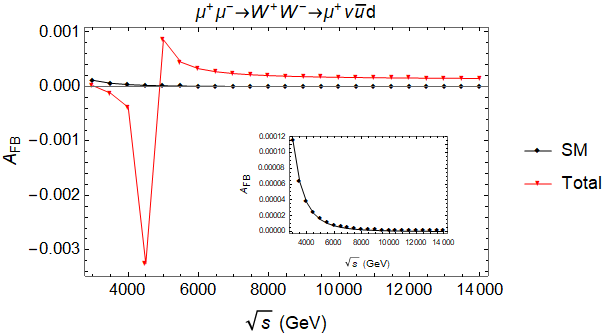} 
          \caption{\label{Fig.5}  Dependence of the forward-backward asymmetry $A_{\text{FB}}$ on the center-of-mass energy $\sqrt{s}$ for the representative $\mu^+\mu^- \to W^+W^- \to \mu^+\nu\bar{u}d$ process. The black and red curves represent the SM prediction and the total contribution (including BSM mediators), respectively. The inset zooms in on the smooth, monotonically decreasing behavior of the SM background. The input parameters are chosen as in Fig.\ref{Fig.2}.} 
    \end{center}
\end{figure}

\hspace*{1cm}The energy dependence of the forward-backward asymmetry for the SM and the total scenario under the polarization configuration $(P_{\mu^-},P_{\mu^+})=(0.8,-0.8)$ is shown in Fig.\ref{Fig.5}, while the numerical values are summarized in Table \ref{tab4}.  The SM prediction remains positive and decreases monotonically over the considered energy range. In contrast, the total asymmetry exhibits a pronounced variation in the vicinity of the KK-graviton resonance. Below the resonance, the total asymmetry changes from a small positive value at $\sqrt{s}=3 \mathrm{TeV}$ to a negative value at $\sqrt{s}=4 \mathrm{TeV}$. It reaches a pronounced negative minimum near the resonance region and then changes sign, becoming positive above the resonance. In particular, the asymmetry reaches $8.603\times10^{-4}$ at $\sqrt{s}=5 \mathrm{TeV}$. This behavior is qualitatively different from the smooth energy dependence of the SM prediction. The sign changing pattern can be understood from the energy dependence of the KK-graviton propagator and its interference with the SM electroweak amplitudes. Across the resonance region, the real part of the Breit--Wigner propagator changes sign, leading to a change in the sign of the relevant interference contribution. This produces a dispersive structure in the angular distribution and, consequently, in $A_{\mathrm{FB}}$. The result highlights the complementary role of angular observables in probing the KK-graviton contribution, since the information contained in the forward-backward asymmetry is not fully captured by the inclusive cross-section. Above the resonance region, the total asymmetry remains positive and decreases gradually with increasing energy. At $\sqrt{s}=14 \mathrm{TeV}$, it is still approximately $1.504\times10^{-4}$, substantially larger than the SM prediction of $0.0025\times10^{-4}$. This difference indicates that off-shell KK-graviton effects can remain visible in the angular observable even when the collision energy is well above the resonance region. Nevertheless, the difference between the theoretical predictions should not by itself be interpreted as an experimental significance. A dedicated analysis of the statistical and systematic uncertainties of $A_{\mathrm{FB}}$ would be required to quantify its discovery or exclusion potential. The SM asymmetry decreases monotonically from $1.143\times10^{-4}$ at $\sqrt{s}=3 \mathrm{TeV}$ to $0.0025\times10^{-4}$ at $\sqrt{s}=14 \mathrm{TeV}$. The total asymmetry, on the other hand, changes sign between 3 and 4 $\mathrm{TeV}$ and again between 4 and 5 $ \mathrm{TeV}$, reflecting the rapid variation of the interference contribution around the KK-graviton resonance. The negative value at $4~\mathrm{TeV}$ and the positive value at $5~\mathrm{TeV}$ provide quantitative evidence for the sign reversal observed in Fig.\ref{Fig.5}. At higher energies, the asymmetry decreases gradually but remains larger than the SM prediction. The table therefore demonstrates that the effect is not restricted to the immediate resonance region. The energy points listed in Table \ref{tab4} are benchmark values, whereas the location and magnitude of the minimum shown in Fig.\ref{Fig.5} are inferred from the continuous energy dependence. Accordingly, the precise position of the minimum should be discussed with reference to the plotted curve rather than inferred from the relatively sparse benchmark points in the table.

  \begin{table}[!htb]
 	  	  \caption{\label{tab4} Center-of-mass energy dependence of the forward–backward asymmetry $A_{\text{FB}}$ (in units of $10^{-4}$) in the SM and the NP scenario (Total) for the semi-leptonic processes $\mu^+\mu^- \to W^+W^- \to \mu^+\nu \bar{q}_i q_j$ over $\sqrt{s} = 3\text{--}14\text{ TeV}$ under the $(P_{\mu^-}, P_{\mu^+}) = (0.8, -0.8)$ beam polarization configuration.}
 	  	   	  	  \vspace*{0.25cm}
 	  	\begin{center}
 	   	  \begin{tabular}{|c|c|c|c|c|c|c|c|c|c|c|c|c|c|}     	 
 	   	  \hline
  $\sqrt{s} $(TeV) &&  3 & 4 & 5 & 6 & 7 & 8 & 9 & 10 &11 & 12 & 13 & 14\\
\hline
$A_{FB} (\times 10^{-4})$  & SM& 1.143&0.367&0.152&0.073&0.039&0.023&0.015&0.0095&0.0065&0.0046&0.0034&0.0025\\
\hline
$A_{FB} (\times 10^{-4})$ & Total& 0.158&-3.810&8.603&3.287&2.382&2.016&1.823&1.706&1.628&1.574&1.534&1.504\\
\hline
						 	 \end{tabular}
    \end{center}
   \end{table}      
   
\hspace*{1cm}To clarify the contribution of NP, we use a $\chi^{2}$ analysis with systematic errors to determine the sensitivities of the new contributions at the multi-TeV muon colliders. The $\chi^{2}$ function is defined as follows \cite{SporKoksal2022}
 \begin{equation} \label{chi}
 \chi^{2} = \left(\dfrac{\sigma_{SM} - \sigma_{NP}}{\sigma_{SM} \sqrt{(\delta_{st})^{2}+(\delta_{sys})^{2}}}\right)^{2},
\end{equation}     
where $\sigma_{SM}$ is the cross-section of SM backgrounds, $\sigma_{NP}$ is the cross-section containing contributions from presence of both NP beyond the SM and SM backgrounds, defined by $\sigma_{NP} = \sigma_{SM} + \sigma_{INT} + \sigma_{BSM}$. Here, $\sigma_{INT}$ is the interference term between the SM and the NP contribution and $\sigma_{BSM}$ is the contribution due to BSM physics, respectively. $\delta_{st} = \dfrac{1}{\sqrt{N_{SM}}} = \dfrac{1}{\sqrt{\sigma_{SM} \times \mathcal{L}}}$ and $\delta_{sys}$ are the statistical error and the systematic error, respectively. $N_{SM} = \sigma_{SM} \times \mathcal{L}$ is the number of events of SM backgrounds, $\mathcal{L}$ is the integrated luminosity. The systematic error is chosen as $\delta_{sys} = 5\%$ \cite{SporKoksal2022}. The results show that the radion-Higgs and KK-graviton contributions yield extremely small $\chi^2$ values in the inclusive cross-section analysis for the benchmark parameters considered. In contrast, the anomalous gauge contributions produce substantially larger deviations from the SM prediction. For example, in the $\bar{u}d$ channel, the individual values of $\chi^2_\gamma$ and $\chi^2_Z$ are approximately $0.30$ and $0.13$, respectively, whereas the scalar and KK-graviton contributions are several orders of magnitude smaller. An important feature of Table~\ref{tab5} is that the combined $\chi^2$ value is smaller than the individual anomalous-gauge contributions. This is not inconsistent with the definition of the estimator. The individual values are obtained by considering the corresponding NP contributions separately, whereas the combined value is calculated from the complete amplitude, including all relevant interference effects. Therefore, the combined estimator is not the sum of the individual estimators. The interference among the different contributions can partially compensate the deviations from the SM prediction, resulting in a smaller combined $\chi^2$. For the first five final states, the combined $\chi^2$ values are nearly independent of the collision energy and quark flavor, remaining close to $0.027$ at $10$ and $14~\mathrm{TeV}$. This behavior indicates that the relative sensitivity becomes weakly dependent on the overall CKM normalization once sufficiently large event samples are available. The $\bar{u}b$ channel exhibits a more noticeable reduction at $3~\mathrm{TeV}$, where the suppressed CKM factor leads to a smaller event sample. At higher energies, the increased statistics reduce this difference and bring the combined $\chi^2$ closer to the values obtained for the other channels. The small $\chi^2$ values associated with the scalar and KK-graviton contributions should be interpreted specifically within the inclusive rate analysis and the benchmark parameters adopted here. They do not imply that these contributions are unobservable in all observables. In particular, the energy dependent behavior of $A_{\mathrm{FB}}$ discussed above demonstrates that angular observables can provide complementary information on the KK-graviton contribution.

    \begin{longtable}{|c|c|c|c|c|c|}   
 	  	  \caption{ Individual and combined $\chi^2$ values for the radion–Higgs ($\chi^2_{\phi h}$), first KK graviton ($\chi^2_{G_1}$), anomalous $WW\gamma$ ($\chi^2_{\gamma}$), anomalous $WWZ$ ($\chi^2_{Z}$), and NP ($\chi^2$) contributions in the semi-leptonic processes $\mu^+\mu^- \to W^+W^- \to \mu^+\nu \bar{q}_i q_j$ at $\sqrt{s} = 3, 10,$ and $14\text{ TeV}$ under the $(P_{\mu^-}, P_{\mu^+}) = (0.8, -0.8)$. The systematic error is chosen as $\delta_{sys} = 5\%$ }
\label{tab5}\\ 	 
 	   	  \hline
    $\sqrt{s}$ (TeV) & $\chi_{\phi h}^{2}$& $\chi_{G_{1}}^{2}$& $\chi_{\gamma}^{2}$  & $\chi_{Z}^{2}$ & $\chi^{2}$  \\
	\hline 
\endfirsthead
\multicolumn{6}{c}%
{{\tablename\ \thetable{} -- continued from previous page}} \\
\hline
 $\sqrt{s}$ (TeV) & $\chi_{\phi h}^{2}$& $\chi_{G_{1}}^{2}$& $\chi_{\gamma}^{2}$  & $\chi_{Z}^{2}$ & $\chi^{2}$\\
\hline
\endhead

\hline
\multicolumn{6}{r}{{Continued on next page}} \\
\endfoot

\hline
\endlastfoot

 	   	  \multicolumn{6}{|c|}{ Final state: $\mu^{+} \nu \overline{u}d$ }\\
 	   	  \cline{1-6}
 				3&2.360$\times 10^{-13}$ &2.284$\times 10^{-9}$ &0.3043 &0.1362 &0.0268 \\
10 &2.028$\times 10^{-15}$&2.213$\times 10^{-11}$ &0.3087 &0.1379 &0.0271 \\
14 &4.389$\times 10^{-16}$ &1.532 $\times 10^{-12}$&0.3089 &0.1380 & 0.0271\\
\hline

  \multicolumn{6}{|c|}{ Final state: $\mu^{+} \nu \overline{c}s$ }\\
 	   	  \cline{1-6}
 				3&2.360 $\times 10^{-13}$ &2.284$\times 10^{-9}$ &0.3042 &0.1363 &0.0268 \\
10 &2.028 $\times 10^{-15}$ &2.213$\times 10^{-11}$ &0.3087 & 0.1379& 0.0271\\
14 &4.389$\times 10^{-16}$ &1.532 $\times 10^{-12}$&0.3089 &0.1380 & 0.0271\\
\hline

  \multicolumn{6}{|c|}{ Final state: $\mu^{+} \nu \overline{u}s$ }\\
 	   	  \cline{1-6}
 				3&2.359$\times 10^{-13}$ &2.284$\times 10^{-9}$ & 0.3042&0.1362 &0.0268  \\
10 &2.028  $\times 10^{-15}$&2.213 $\times 10^{-11}$&0.3087&0.1379 &0.0271\\
14 &4.389 $\times 10^{-16}$&1.532$\times 10^{-12}$ &0.3089& 0.1380&0.0271 \\
\hline

  \multicolumn{6}{|c|}{ Final state: $\mu^{+} \nu \overline{c}d$ }\\
 	   	  \cline{1-6}
 				3& 2.359$\times 10^{-13}$&2.284$\times 10^{-9}$ & 0.3042& 0.1362& 0.0268 \\
10 & 2.028$\times 10^{-15}$ &2.213$\times 10^{-11}$ &0.3087 &0.1379 &0.0271 \\
14 &4.389$\times 10^{-16}$ & 1.532$\times 10^{-12}$&0.3089 &0.1380 &0.0271 \\
\hline

  \multicolumn{6}{|c|}{ Final state: $\mu^{+} \nu \overline{c}b$ }\\
 	   	  \cline{1-6}
 				3& 2.341$\times 10^{-13}$&2.266$\times 10^{-9}$ & 0.3018&0.135 & 0.0265\\
10 &2.028 $\times 10^{-15}$ &2.213$\times 10^{-11}$ &0.3086 &0.1379 &0.0271 \\
14 &4.389$\times 10^{-16}$ & 1.532$\times 10^{-12}$&0.3089 & 0.1380&0.0271\\
\hline

  \multicolumn{6}{|c|}{ Final state: $\mu^{+} \nu \overline{u}b$ }\\
 	   	  \cline{1-6}
 				3&1.145$\times 10^{-13}$ &1.108 $\times 10^{-9}$& 0.1475& 0.0661&0.0129 \\
10 & 2.008$\times 10^{-15}$ & 2.192$\times 10^{-11}$&0.3056 &0.1366&0.0268 \\
14 &4.378$\times 10^{-16}$&1.528 $\times 10^{-12}$&0.3081&0.1376 &0.0270 \\
\hline
\end{longtable}
     			
\hspace*{1cm}The 95\% CL limits of anomalous $\Delta \kappa_{\gamma}, \lambda_{\gamma}, \Delta \kappa_{Z}, \text{and} \lambda_{Z}$ couplings in Tables \ref{tab6} - \ref{tab9} are obtained by solving $\chi^{2} = 3.84$ without and with systematic error 3\%, 5\% for Eq.\ref{chi}. The intervals are obtained by solving $\chi^2=3.84$ for one varied coupling at a time, while the remaining anomalous couplings are fixed at their SM values. Thus, the results represent individual one-parameter constraints rather than a simultaneous fit to all four anomalous couplings. Table~\ref{tab6} presents the constraints on $\Delta\kappa_\gamma$. In the statistics dominated scenario, $\delta_{\mathrm{sys}}=0\%$, the allowed intervals become narrower as the collision energy increases. The strongest constraints are obtained in the CKM favored $\bar{u}d$ and $\bar{c}s$ channels, which provide the largest event samples. At $\sqrt{s}=14~\mathrm{TeV}$, for example, the interval in the $\bar{u}d$ channel reaches approximately
\begin{equation}
    -1.23\times10^{-5}
    \lesssim \Delta\kappa_\gamma
    \lesssim 1.23\times10^{-5}.
\end{equation}
The constraints become progressively weaker for the CKM suppressed channels, particularly for the $\bar{u}b$ final state. This behavior reflects the dependence of the statistical uncertainty on the expected number of SM events. When systematic uncertainties of $3\%$ and $5\%$ are included, the allowed intervals become considerably wider and their dependence on the collision energy and final state flavor is strongly reduced. For the CKM favored channels, the limits approach approximately $[-0.039, 0.040]$ and $[-0.064, 0.067]$ for the two systematic uncertainty scenarios, respectively. This convergence indicates that the sensitivity becomes dominated by the assumed systematic uncertainty rather than by the available event statistics. Consequently, increasing the collision energy or selecting a channel with a larger CKM factor provides only a limited improvement once the systematic uncertainty dominates. The constraints on $\lambda_\gamma$ are shown in Table~\ref{tab7}. Similar to the behavior observed for $\Delta\kappa_\gamma$, the statistics dominated limits become tighter with increasing collision energy and are strongest in the CKM favored channels. At $\sqrt{s}=14~\mathrm{TeV}$, the allowed interval in the $\bar{u}d$ channel is approximately
\begin{equation}
    -3.61\times10^{-3}
    \lesssim \lambda_\gamma
    \lesssim 4.55\times10^{-3}.
\end{equation}
The constraints become weaker in the CKM-suppressed channels, with the $\bar{u}b$ mode giving the broadest interval among the six final states. The inclusion of systematic uncertainties substantially weakens the constraints. For $\delta_{\mathrm{sys}}=3\%$ and $5\%$, the allowed intervals approach approximately $[-0.228, 0.229]$ and $[-0.294, 0.295]$, respectively, for the CKM-favored channels at high energies. The relatively small differences among the final states in these scenarios indicate that the sensitivity is no longer primarily controlled by the event yield. Instead, it is limited by the assumed systematic uncertainty. The comparison with the $\Delta\kappa_\gamma$ constraints should be made in terms of the resulting intervals for each coupling, rather than by assuming that the two parameters have identical effects on the production amplitude. Their different Lorentz structures lead to different energy dependences and interference patterns, which are reflected in the distinct numerical limits. Table~\ref{tab8} presents the projected constraints on $\Delta\kappa_Z$. In the absence of systematic uncertainty, the limits improve substantially as the collision energy increases. For the $\bar{u}d$ channel, the allowed interval narrows from approximately $[-1.56\times10^{-3},1.56\times10^{-3}]$ at $3~\mathrm{TeV}$ to
\begin{equation}
    -7.45\times10^{-5}
    \lesssim \Delta\kappa_Z
    \lesssim 7.45\times10^{-5}
\end{equation}
at $14~\mathrm{TeV}$. As in the previous cases, the constraints become weaker for the CKM suppressed channels because of their smaller event yields. When systematic uncertainties are included, the intervals become much wider and approach nearly energy independent values. For the $\bar{u}d$ channel, they are approximately $[-0.240, 0.233]$ and $[-0.404, 0.385]$ for $\delta_{\mathrm{sys}}=3\%$ and $5\%$, respectively, at high collision energies. The relatively weak dependence on the final state flavor in these scenarios again indicates that the systematic uncertainty limits the improvement that can be achieved by increasing the event statistics. Compared with the corresponding photon associated coupling, the constraints on $\Delta\kappa_Z$ are weaker in the benchmark scenarios considered. This behavior is consistent with the smaller contribution of the $WWZ$ interaction relative to the $WW\gamma$ contribution in the production amplitude. Nevertheless, the sensitivity to $\Delta\kappa_Z$ is determined by the full amplitude and its interference structure, and should not be inferred solely from the relative sizes of the isolated gauge contributions. The constraints on $\lambda_Z$ are presented in Table~\ref{tab9}. In the statistics dominated scenario, the allowed intervals become narrower as the collision energy increases. The strongest constraint is obtained in the CKM favored $\bar{u}d$ channel, for which the interval at $\sqrt{s}=14~\mathrm{TeV}$ is approximately
\begin{equation}
    -2.75\times10^{-2}
    \lesssim \lambda_Z
    \lesssim 2.18\times10^{-2}.
\end{equation}
The limits become progressively weaker in the CKM-suppressed channels. In particular, no useful constraint is obtained for the $\bar{u}b$ channel at $3~\mathrm{TeV}$ because of its very small expected event yield. A distinctive feature of Table~\ref{tab9} is that no allowed interval is obtained when systematic uncertainties of $3\%$ or $5\%$ are included. Within the adopted $\chi^2$ prescription, the cross-section deviations induced by varying $\lambda_Z$ are insufficient to satisfy the criterion for a 95\% CL constraint under these systematic uncertainty assumptions. The dashes in the table therefore indicate that no constraint is obtained within the considered setup; they should not be interpreted as vanishing coupling limits. This result highlights the relatively weak sensitivity to $\lambda_Z$ in the inclusive cross-section analysis. It also demonstrates that the projected constraints on anomalous couplings can be strongly affected by systematic uncertainties, even when the collider provides a large event sample. Improving the sensitivity to $\lambda_Z$ may therefore require better control of systematic effects or the use of additional observables and differential distributions that retain more information about the underlying interaction structure.\\
\hspace*{1cm} Taken together, Tables~\ref{tab6}-\ref{tab9} demonstrate the transition from a statistics dominated regime to a systematics dominated regime. When $\delta_{\mathrm{sys}}=0\%$, the constraints improve with increasing collision energy and follow the expected hierarchy of the CKM matrix elements. The CKM favored channels provide the strongest limits because they yield larger event samples, whereas the suppressed channels, especially $\bar{u}b$, give weaker constraints. Once systematic uncertainties of $3\%$ or $5\%$ are introduced, the differences among the channels and collision energies become much smaller for $\Delta\kappa_\gamma$, $\lambda_\gamma$, and $\Delta\kappa_Z$. The sensitivity approaches a saturation regime in which the total uncertainty is dominated by the systematic component. The absence of constraints on $\lambda_Z$ in these scenarios further illustrates the importance of systematic control for precision measurements at future muon colliders. The projected limits should be compared with existing collider constraints only after taking into account the definitions of the anomalous couplings, the assumptions concerning the remaining parameters, and the statistical treatment adopted in each analysis. In particular, the intervals presented here are obtained from a one parameter at a time analysis and should not be interpreted as simultaneous constraints on the four anomalous couplings. Within these assumptions, the results indicate that a multi-TeV muon collider could provide strong constraints on selected anomalous gauge couplings in the statistics dominated regime. However, the substantial degradation of the limits when systematic uncertainties are included shows that improved control of experimental uncertainties will be essential to fully exploit this potential.
 \begin{longtable}{|c|c|c|c|}   
 	  	  \caption{95\% CL sensitivity bounds on the anomalous coupling $\Delta\kappa_\gamma$ across all six semileptonic final states $\mu^+\mu^- \to W^+W^- \to \mu^+\nu \bar{q}_i q_j$ at center-of-mass energies $\sqrt{s} = 3, 10,$ and $14\text{ TeV}$, evaluated under systematic uncertainties $\delta_{\text{sys}} = 0\%, 3\%,$ and $5\%$.}
\label{tab6}\\ 	 
 	   	  \hline
    $\sqrt{s}$ (TeV) & $\delta_{sys} = 0\%$& $\delta_{sys} = 3\%$  & $\delta_{sys} = 5\%$  \\
	\hline 
\endfirsthead
\multicolumn{4}{c}%
{{\tablename\ \thetable{} -- continued from previous page}} \\
\hline
  $\sqrt{s}$ (TeV) & $\delta_{sys} = 0\%$& $\delta_{sys} = 3\%$  & $\delta_{sys} = 5\%$  \\
\hline
\endhead

\hline
\multicolumn{4}{r}{{Continued on next page}} \\
\endfoot

\hline
\endlastfoot

 	   	  \multicolumn{4}{|c|}{ Final state: $\mu^{+} \nu \overline{u}d$ }\\
 	   	  \cline{1-4}
 				3&[-0.00025909, 0.00025914] & [-0.0395265, 0.0407231] & [-0.0652616, 0.068592] \\
10 & [-0.0000244116, 0.0000244122]& [-0.0386243, 0.0397788] & [-0.0637799, 0.0669931]\\
14 & [-0.0000123256, 0.0000123258] &[-0.0385804, 0.0397329] & [-0.0637078, 0.0669153]\\
\hline

  \multicolumn{4}{|c|}{ Final state: $\mu^{+} \nu \overline{c}s$ }\\
 	   	  \cline{1-4}
 				3&[-0.000259498, 0.000259548] &[-0.0395265, 0.0407231]&[-0.0652616, 0.068592]  \\
10 &[-0.00002445, 0.0000244508] &[-0.0386243, 0.0397788] &[-0.0637799, 0.0669931] \\
14 &[-0.000012345, 0.0000123452]  &[-0.0385804, 0.0397329] & [-0.0637078, 0.0669153]\\
\hline

 \multicolumn{4}{|c|}{ Final state: $\mu^{+} \nu \overline{u}s$ }\\
 	   	  \cline{1-4}
 				3&[-0.00112021, 0.00112115] &[-0.0395409, 0.0407384] & [-0.0652701, 0.0686014]  \\
10 &[-0.000105578, 0.000105587] &[-0.0386244, 0.0397789] & [-0.06378, 0.0669931]\\
14 & [-0.0000533077, 0.00005331] & [-0.0385804, 0.0397329]&[-0.0637078, 0.0669153]\\
\hline

 \multicolumn{4}{|c|}{ Final state: $\mu^{+} \nu \overline{c}d$ }\\
 	   	  \cline{1-4}
 				3&[-0.00112021, 0.00112115] &[-0.0395409, 0.0407384] & [-0.0652701, 0.0686014]  \\
10 &[-0.000105578, 0.000105587] &[-0.0386244, 0.0397789] & [-0.06378, 0.0669931]\\
14 & [-0.0000533077, 0.00005331] & [-0.0385804, 0.0397329]&[-0.0637078, 0.0669153]\\
\hline

 \multicolumn{4}{|c|}{ Final state: $\mu^{+} \nu \overline{c}b$ }\\
 	   	  \cline{1-4}
 				3&[-0.00600223, 0.00602912] &[-0.0399614, 0.0411849] &[-0.0655188, 0.0688762]  \\
10 &[-0.000566627, 0.000566869] &[-0.0386283, 0.039783] &[-0.0637822, 0.0669956] \\
14 & [-0.000286122, 0.000286183] &[-0.0385814, 0.0397339] & [-0.0637084, 0.0669159]\\
\hline

 \multicolumn{4}{|c|}{ Final state: $\mu^{+} \nu \overline{u}b$ }\\
 	   	  \cline{1-4}
 				3& [-0.0672031, 0.0707402]&[-0.0774762, 0.0822177] &[-0.0927841, 0.0996736]  \\
10 &[-0.00647374, 0.00650537] & [-0.0391429, 0.0403291]& [-0.0640868, 0.0673318]\\
14 &[-0.00327253, 0.0032806]  & [-0.0387135, 0.039874]&[-0.0637863, 0.0670018]\\
\hline
\end{longtable}

 \begin{longtable}{|c|c|c|c|}   
 	  	  \caption{95\% CL sensitivity bounds on the anomalous coupling $\lambda_\gamma$ for the six exclusive decay channels $\mu^+\mu^- \to W^+W^- \to \mu^+\nu \bar{q}_i q_j$ at $\sqrt{s} = 3, 10,$ and $14\text{ TeV}$ with systematic uncertainty scenarios $\delta_{\text{sys}} = 0\%, 3\%,$ and $5\%$.}
\label{tab7}\\ 	 
 	   	  \hline
    $\sqrt{s}$ (TeV) & $\delta_{sys} = 0\%$& $\delta_{sys} = 3\%$  & $\delta_{sys} = 5\%$  \\
	\hline 
\endfirsthead
\multicolumn{4}{c}%
{{\tablename\ \thetable{} -- continued from previous page}} \\
\hline
  $\sqrt{s}$ (TeV) & $\delta_{sys} = 0\%$& $\delta_{sys} = 3\%$  & $\delta_{sys} = 5\%$  \\
\hline
\endhead

\hline
\multicolumn{4}{r}{{Continued on next page}} \\
\endfoot

\hline
\endlastfoot

 	   	  \multicolumn{4}{|c|}{ Final state: $\mu^{+} \nu \overline{u}d$ }\\
 	   	  \cline{1-4}
 				3&[-0.0110461, 0.0316128]&[-0.222431, 0.242998]  & [-0.290031, 0.310597]\\
10 &[-0.00485041, 0.00670168]&[-0.227498, 0.229349] &[-0.293967, 0.295819]\\
14&[-0.00360521, 0.00454975]&[-0.227753, 0.228697] &[-0.294164, 0.295109]\\
\hline

  \multicolumn{4}{|c|}{ Final state: $\mu^{+} \nu \overline{c}s$ }\\
 	   	  \cline{1-4}
 				3&[-0.011059, 0.0316257]& [-0.222431, 0.242998]  &[-0.290031, 0.310597] \\
10 &[-0.00488683, 0.0067061]&[-0.227498, 0.229349]  &[-0.293967, 0.295819]\\
14&[-0.00360838, 0.00455292]& [-0.227753, 0.228697] &[-0.294164, 0.295109]\\
\hline

 \multicolumn{4}{|c|}{ Final state: $\mu^{+} \nu \overline{u}s$ }\\
 	   	  \cline{1-4}
 				3&[-0.0299166, 0.0504833]&[-0.222474, 0.243041]   & [-0.290051, 0.310617]\\
10 &[-0.0109675, 0.0128187]&[-0.227499, 0.22935]  &[-0.293967, 0.295819]\\
14&[-0.0079637, 0.00890823]&[-0.227753, 0.228697]  &[-0.294164, 0.295109]\\
\hline

 \multicolumn{4}{|c|}{ Final state: $\mu^{+} \nu \overline{c}d$ }\\
 	   	  \cline{1-4}
 				3&[-0.0299166, 0.0504833]&[-0.222474, 0.243041]  &[-0.290051, 0.310617] \\
10 &[-0.0109675, 0.0128187]&[-0.227499, 0.22935]  &[-0.293967, 0.295819]\\
14&[-0.0079637, 0.00890823]& [-0.227753, 0.228697] &[-0.294164, 0.295109]\\
\hline

 \multicolumn{4}{|c|}{ Final state: $\mu^{+} \nu \overline{c}b$ }\\
 	   	  \cline{1-4}
 				3&[-0.0803407, 0.100907]&[-0.223724, 0.244291]  & [-0.290635, 0.311202]\\
10 &[-0.026561, 0.0284123]&[-0.22751, 0.229361]  &[-0.293973, 0.295824]\\
14&[-0.0190477, 0.0199922]& [-0.227756, 0.2287] &[-0.294166, 0.29511]\\
\hline

 \multicolumn{4}{|c|}{ Final state: $\mu^{+} \nu \overline{u}b$ }\\
 	   	  \cline{1-4}
 				3&[-0.294567, 0.315134]&[-0.317623, 0.338189]  & [-0.349518, 0.370085]\\
10 &[-0.0920366, 0.0938879]&[-0.229049, 0.2309]  &[-0.294693, 0.296544]\\
14&[-0.0655626, 0.0665071]&[-0.228151, 0.229096]  &[-0.29435, 0.295295]\\
\hline
\end{longtable}

 \begin{longtable}{|c|c|c|c|}   
 	  	  \caption{95\% CL exclusion intervals for the anomalous coupling $\Delta\kappa_Z$ across the six hadronic decay modes $\mu^+\mu^- \to W^+W^- \to \mu^+\nu \bar{q}_i q_j$ at $\sqrt{s} = 3, 10,$ and $14\text{ TeV}$, incorporating $\delta_{\text{sys}} = 0\%, 3\%,$ and $5\%$.}
\label{tab8}\\ 	 
 	   	  \hline
    $\sqrt{s}$ (TeV) & $\delta_{sys} = 0\%$& $\delta_{sys} = 3\%$  & $\delta_{sys} = 5\%$  \\
	\hline 
\endfirsthead
\multicolumn{4}{c}%
{{\tablename\ \thetable{} -- continued from previous page}} \\
\hline
  $\sqrt{s}$ (TeV) & $\delta_{sys} = 0\%$& $\delta_{sys} = 3\%$  & $\delta_{sys} = 5\%$  \\
\hline
\endhead

\hline
\multicolumn{4}{r}{{Continued on next page}} \\
\endfoot

\hline
\endlastfoot

 	   	  \multicolumn{4}{|c|}{ Final state: $\mu^{+} \nu \overline{u}d$ }\\
 	   	  \cline{1-4}
 				3&[-0.00156467, 0.00156437]&[-0.245883, 0.238658]  &[-0.414154, 0.394046] \\
10 &[-0.000147523, 0.000147519]&[-0.240384, 0.233407]  &[-0.40484, 0.385423]\\
14&[-0.0000744873, 0.0000744873]&[-0.240116, 0.233152]  &[-0.404387, 0.385003]\\
\hline

  \multicolumn{4}{|c|}{ Final state: $\mu^{+} \nu \overline{c}s$ }\\
 	   	  \cline{1-4}
 				3&[-0.00156714, 0.00156683]&[-0.245883, 0.238658]  &[-0.414154, 0.394046] \\
10 &[-0.000147756, 0.000147753]&[-0.240384, 0.233407]  &[-0.40484, 0.385423]\\
14&[-0.0000746047, 0.0000746051]&[-0.240116, 0.233152]  &[-0.404387, 0.385003]\\
\hline

 \multicolumn{4}{|c|}{ Final state: $\mu^{+} \nu \overline{u}s$ }\\
 	   	  \cline{1-4}
 				3&[-0.00676941, 0.00676377]&[-0.245976, 0.238745]  & [-0.414211, 0.394097]\\
10 &[-0.000638062, 0.00063801]&[-0.240385, 0.233408]  &[-0.404841, 0.385424]\\
14&[-0.000322165, 0.000322154]&[-0.240116, 0.233152]  &[-0.404387, 0.385003]\\
\hline

 \multicolumn{4}{|c|}{ Final state: $\mu^{+} \nu \overline{c}d$ }\\
 	   	  \cline{1-4}
 				3&[-0.00676941, 0.00676377]&[-0.245976, 0.238745]  &[-0.414211, 0.394097] \\
10 &[-0.000638062, 0.00063801]&[-0.240385, 0.233408]  &[-0.404841, 0.385424]\\
14&[-0.000322165, 0.000322154]& [-0.240116, 0.233152] &[-0.404387, 0.385003]\\
\hline

 \multicolumn{4}{|c|}{ Final state: $\mu^{+} \nu \overline{c}b$ }\\
 	   	  \cline{1-4}
 				3&[-0.0364034, 0.0362411]&[-0.248672, 0.241285]  & [-0.41587, 0.395598]\\
10 &[-0.0034256, 0.00342414]&[-0.240409, 0.233431]  &[-0.404856, 0.385437]\\
14&[-0.00172948, 0.00172911]&[-0.240123, 0.233158]  &[-0.404391, 0.385007]\\
\hline

 \multicolumn{4}{|c|}{ Final state: $\mu^{+} \nu \overline{u}b$ }\\
 	   	  \cline{1-4}
 				3&[-0.427125, 0.405768]& [-0.496426, 0.467796] & [-0.601823, 0.560224]\\
10 &[-0.0393121, 0.0391209]&[-0.243709, 0.236541]  &[-0.406887, 0.387278]\\
14&[-0.0198255, 0.0197768]&[-0.240969, 0.233956]  &[-0.40491, 0.385477]\\
\hline
\end{longtable}

 \begin{longtable}{|c|c|c|c|}   
 	  	  \caption{95\% CL sensitivity limits on the anomalous coupling $\lambda_Z$ for the six final states $\mu^+\mu^- \to W^+W^- \to \mu^+\nu \bar{q}_i q_j$ at $\sqrt{s} = 3, 10,$ and $14\text{ TeV}$.}
\label{tab9}\\ 	 
 	   	  \hline
    $\sqrt{s}$ (TeV) & $\delta_{sys} = 0\%$& $\delta_{sys} = 3\%$  & $\delta_{sys} = 5\%$  \\
	\hline 
\endfirsthead
\multicolumn{4}{c}%
{{\tablename\ \thetable{} -- continued from previous page}} \\
\hline
  $\sqrt{s}$ (TeV) & $\delta_{sys} = 0\%$& $\delta_{sys} = 3\%$  & $\delta_{sys} = 5\%$  \\
\hline
\endhead

\hline
\multicolumn{4}{r}{{Continued on next page}} \\
\endfoot

\hline
\endlastfoot
 	   	  \multicolumn{4}{|c|}{ Final state: $\mu^{+} \nu \overline{u}d$ }\\
 	   	  \cline{1-4}
 				3&[-0.191, 0.0667]&-  &- \\
10 &[-0.040, 0.029]&  -&-\\
14&[-0.0274931, 0.0217888]&-  &-\\
\hline

  \multicolumn{4}{|c|}{ Final state: $\mu^{+} \nu \overline{c}s$ }\\
 	   	  \cline{1-4}
 				3&[-0.190954,0.0667734]&-  & -\\
10 &[-0.0405262, 0.0293372]&-  &-\\
14&[-0.0275123, 0.0218079]&-  &-\\
\hline

 \multicolumn{4}{|c|}{ Final state: $\mu^{+} \nu \overline{u}s$ }\\
 	   	  \cline{1-4}
 				3&[-0.304815, 0.180635]& - & -\\
10 &[-0.0774641, 0.0662765]&-  &-\\
14&[-0.0538343, 0.0481271]& - &-\\
\hline

 \multicolumn{4}{|c|}{ Final state: $\mu^{+} \nu \overline{c}d$ }\\
 	   	  \cline{1-4}
 				3&[-0.304815, 0.180635]&-  &- \\
10 &[-0.0774641, 0.0662765]&-  &-\\
14&[-0.0538343, 0.0481271]& - &-\\
\hline

 \multicolumn{4}{|c|}{ Final state: $\mu^{+} \nu \overline{c}b$ }\\
 	   	  \cline{1-4}
 				3&[-0.609273, 0.485092]& - &- \\
10 &[-0.171696, 0.160509]&  -&-\\
14&[-0.120818, 0.11511]&  -&-\\
\hline

 \multicolumn{4}{|c|}{ Final state: $\mu^{+} \nu \overline{u}b$ }\\
 	   	  \cline{1-4}
 				3&-& - &- \\
10 &[-0.567366, 0.556179]&-  &-\\
14&[-0.40192, 0.396212]& - &-\\
\hline
\end{longtable}

\section{Conclusion}
\hspace*{1cm} In this work, we have investigated the semileptonic production of W boson pairs in high energy muon collisions, $\mu^+\mu^-\to W^+W^-\to\mu^+\nu_\mu\,\bar q_i q_j,$ at center-of-mass energies of 3, 10, and 14 TeV. Six exclusive quark flavor channels have been considered to examine the effects of the SM contributions, KK- gravitons, radion–Higgs mixing, and anomalous $WW\gamma$ and $WWZ$ couplings. For the RS scenario, we have adopted the representative benchmark $m_{G_1} = 4.59~\mathrm{TeV}$, corresponding to the observed 95\% CL lower mass limit obtained from the dimuon channel at the LHC for $k/\overline{M}_{\mathrm{Pl}}=0.1$. Our numerical results show that the total cross-sections are predominantly determined by the SM electroweak contributions. As expected, the cross-sections exhibit a clear hierarchy among the different quark flavor channels, mainly reflecting the corresponding CKM matrix elements. The KK-graviton contribution can become significant near its resonance, where the enhancement is governed by the Breit–Wigner propagator. In particular, for the adopted benchmark, the resonance occurs around $\sqrt{s}=4.59~\mathrm{TeV}$. In contrast, the radion–Higgs contribution is strongly suppressed, remaining approximately six to seven orders of magnitude below the total cross-section in the parameter region considered. Beam polarization provides an important means of modifying the relative contributions of the different interactions. The vector and tensor contributions are enhanced in the same sign polarization configurations, whereas the radion–Higgs contribution becomes relatively more pronounced in opposite sign configurations. Although the latter configurations suppress the dominant SM gauge contribution, a larger relative scalar contribution does not necessarily imply a larger event yield or improved experimental sensitivity. The choice of polarization should therefore be considered together with the expected event rates and statistical uncertainties.\\
\hspace*{1cm} The forward–backward asymmetry $A_{\mathrm{FB}}$ provides complementary information on the NP effects. In particular, we find a characteristic sign change in the total asymmetry in the vicinity of the KK-graviton resonance. Its magnitude reaches approximately $-3.810\times10^{-4}$ below the resonance and $8.603\times10^{-4}$ above it for the configurations considered. This behavior can be understood from the energy dependence of the KK-graviton propagator and its interference with the SM amplitude. The asymmetry thus offers an additional observable for studying the resonant structure and interference effects that may not be fully characterized by the total cross section alone.\\
\hspace*{1cm}  We have also estimated the sensitivities to the anomalous triple gauge couplings $\Delta\kappa_\gamma, \lambda_\gamma, \Delta\kappa_Z$, and $\lambda_Z$ using a $\chi^2$ analysis. In the statistics only case, the constraints on $\Delta\kappa_\gamma$ and $\Delta\kappa_Z$ can reach the order of $10^{-5}$ for the CKM favored channels at $\sqrt{s}=14~\mathrm{TeV}$. For the same energy and the $\bar ud$ channel, the allowed intervals are found to be $-3.61\times10^{-3}\leq\lambda_\gamma
\leq4.55\times10^{-3},$ and $-2.75\times10^{-2}\leq\lambda_Z \leq2.18\times10^{-2}.$ These results indicate that high energy muon colliders could provide substantial sensitivity to anomalous triple gauge interactions. However, the inclusion of systematic uncertainties at the levels of 3\% and 5\% significantly weakens the constraints, demonstrating that controlling systematic effects will be essential for exploiting the full potential of such colliders.
Overall, our study demonstrates that semileptonic W pair production at future multi-TeV muon colliders offers a useful framework for investigating both resonant and non-resonant NP effects. The combined analysis of total cross- sections, beam polarization dependence, forward–backward asymmetries, and anomalous coupling sensitivities provides complementary information on possible deviations from the SM. A more realistic assessment of the experimental reach will require the inclusion of detector acceptance, reconstruction efficiencies, and background uncertainties, which are beyond the scope of the present analysis.

\end{document}